\documentclass[%
reprint,
superscriptaddress, 
nofootinbib,
 amsmath,amssymb,
 aps,
pra,
]{revtex4-2}

\usepackage{graphicx}
\usepackage{dcolumn}
\usepackage[table,dvipsnames]{xcolor}
\usepackage[colorlinks=true,
			hyperindex,
		    linkcolor = NavyBlue,
		    anchorcolor = hyperrefblue,
		    citecolor = Green,
		    filecolor = hyperrefblue,
		    urlcolor = NavyBlue,
			breaklinks=true]{hyperref}

\hypersetup{
  pdftitle   = {Super-resolution estimation of energy differences within and between Hamiltonians},
  pdfauthor  = {D{\'a}ire Scully; Emily Haworth; Luis Escalera-Moreno; Bruno Murta; Peter Jung; Christian Gogolin; Martin Kliesch},
  pdfsubject = {Super-resolution post-processing of algorithmic shadow spectroscopy; direct estimation of energy differences between distinct Hamiltonians},
  pdfkeywords= {algorithmic shadow spectroscopy; super-resolution; spectral estimation; MUSIC; root-MUSIC; ESPRIT; classical shadows; energy differences; energy gaps; direct estimation; quantum phase estimation; Hamiltonian gadget; Loschmidt amplitude; quantum chemistry; potential energy surface; molecular geometries},
  pdflang    = {en-US}
}
\usepackage{mathtools}
\usepackage{dsfont} 
\usepackage{graphicx}
\usepackage{todonotes}
\usepackage{quantikz}
\usepackage[capitalize]{cleveref}
\usepackage[nolist]{acronym}
\usepackage{float}

\newcommand{\e}{\ensuremath\mathrm{e}} 
\renewcommand{\i}{\ensuremath\mathrm{i}} 
\DeclareMathOperator{\spec}{spec} 
\DeclareMathOperator{\RMSE}{RMSE} 
\DeclareMathOperator{\Var}{Var} 
\DeclareMathOperator{\diag}{diag} 
\DeclareMathOperator{\round}{round} 

\newcommand{\CC}{\mathbb{C}}

\newcommand{\1}{\mathds{1}} 
\newcommand{\EE}{\mathbb{E}} 

\DeclareMathOperator{\LandauO}{\mathcal{O}} 

\DeclarePairedDelimiterX{\abs}[1]{\lvert}{\rvert}{%
  \ifblank{#1}{\,\cdot\,}{#1}
}   

\DeclarePairedDelimiterX\norm[1]\lVert\rVert{%
  \ifblank{#1}{\,\cdot\,}{#1}
}   

\DeclarePairedDelimiterX{\iiiNorm}[1]{\lvert}{\rvert}{%
  \delimsize\lvert\delimsize\lvert#1\delimsize\rvert\delimsize\rvert%
}

\DeclarePairedDelimiterXPP\snorm[1]{}\lVert\rVert{_\infty}{\ifblank{#1}{\,\cdot\,}{#1}}   

\DeclarePairedDelimiterXPP\twonorm[1]{}\lVert\rVert{_2}{\ifblank{#1}{\,\cdot\,}{#1}}   

\DeclarePairedDelimiterXPP\trnorm[1]{}\lVert\rVert{_1}{\ifblank{#1}{\,\cdot\,}{#1}}   

\DeclarePairedDelimiterXPP\fnorm[1]{}\lVert\rVert{_{\fro}}{\ifblank{#1}{\,\cdot\,}{#1}}   

\DeclarePairedDelimiterXPP\dnorm[1]{}\lVert\rVert{_\diamond}{\ifblank{#1}{\,\cdot\,}{#1}}   

\DeclarePairedDelimiterXPP\cbnorm[1]{}\lVert\rVert{_\mathrm{cb}}{\ifblank{#1}{\,\cdot\,}{#1}}   
\DeclarePairedDelimiterXPP\onenorm[1]{}\lVert\rVert{_{1\rightarrow 1}}{\ifblank{#1}{\,\cdot\,}{#1}}   
\DeclarePairedDelimiterXPP\ddnorm[1]{}\lVert\rVert{_{\diamond\rightarrow \diamond}}{\ifblank{#1}{\,\cdot\,}{#1}}   
\DeclarePairedDelimiterXPP\ssnorm[1]{}\lVert\rVert{_{\infty\rightarrow\infty}}{\ifblank{#1}{\,\cdot\,}{#1}}   

\let\Set\undefined
\DeclarePairedDelimiterX\Set[1]\{\}{%
  
  #1
}

\DeclarePairedDelimiterX\mean[1]{\langle}{\rangle}{%
  \ifblank{#1}{\,\cdot\,}{#1}%
}

\DeclarePairedDelimiterX\innerp[2]{\langle}{\rangle}{%
  \ifblank{#1}{\,\cdot\,}{#1} , \ifblank{#2}{\,\cdot\,}{#2}%
}

\let\bra\undefined
\let\ket\undefined
\let\braket\undefined
\DeclarePairedDelimiter{\bra}{\langle}{\vert}
\DeclarePairedDelimiter{\ket}{\vert}{\rangle}

\DeclarePairedDelimiterX\braket[2]{\langle}{\rangle}%
  {#1\kern0.15ex\delimsize\vert\kern0.15ex\mathopen{}#2}

\DeclarePairedDelimiterX\ketbra[2]{\vert}{\vert}%
  {#1\kern0.15ex\delimsize\rangle\delimsize\langle\kern0.15ex\mathopen{}#2}

\DeclarePairedDelimiterX\sandwich[3]{\langle}{\rangle}%
  {#1\,\delimsize\vert\kern0.15ex\mathopen{}#2\kern0.15ex\delimsize\vert\kern0.15ex\mathopen{}#3}

\DeclarePairedDelimiterX\obraket[2]{(}{)}%
  {#1\kern0.15ex\delimsize\vert\kern0.15ex\mathopen{}#2}

\DeclarePairedDelimiterX\oketbra[2]{\vert}{\vert}%
  {#1\kern0.15ex\delimsize)\delimsize(\kern0.15ex\mathopen{}#2}

\DeclarePairedDelimiterX\osandwich[3]{(}{)}%
  {#1\,\delimsize\vert\kern0.15ex\mathopen{}#2\kern0.15ex\delimsize\vert\kern0.15ex\mathopen{}#3}

\DeclarePairedDelimiterX\enc[1]{\langle}{\rangle}{%
  \ifblank{#1}{\,\cdot\,}{#1}%
}

\newcommand{\dotsR}{\rlap{\kern1.0em \vdots}}   
\newcommand{\dotsL}{{\hspace{-0.0em} \vdots}}   

\newcommand{\tuhh}{%
    Institute for Quantum Inspired and Quantum Optimization,
    Hamburg University of Technology, Germany
}

\newcommand{\covestro}{
    Covestro Deutschland AG, Germany
}

\newcommand{\leiden}{
    Lorentz Institute for Theoretical physics, Leiden University, Netherlands
}

\newcommand{\dlr}{
    German Aerospace Center (DLR) and Technical University Berlin
}

\begin{document}
\title{Super-resolution estimation of energy differences within and between Hamiltonians}

\author{Dáire Scully}
\email{daire.scully@tuhh.de}
\affiliation{\tuhh}

\author{Emily Haworth}
\affiliation{\tuhh}
\affiliation{\covestro}

\author{Luis Escalera-Moreno}
\affiliation{\tuhh}

\author{Bruno Murta}
\affiliation{\tuhh}

\author{Peter Jung}
\affiliation{\dlr}

\author{Christian Gogolin}
\affiliation{\leiden}
\affiliation{\covestro}

\author{Martin Kliesch}
\email{martin.kliesch@tuhh.de}
\affiliation{\tuhh}

\begin{abstract}
    Calculating the energy spectra of quantum-mechanical Hamiltonians is a promising application of quantum computers. 
    Algorithmic shadow spectroscopy aims to achieve this by extracting energy differences from a large collection of time-evolved observables measured via classical shadows.
    In this work, we significantly improve upon the post-processing of algorithmic
    shadow spectroscopy by integrating it with super-resolution methods
    MUSIC and ESPRIT\@. For maximum evolution time $T$, these methods can achieve the Cram\'{e}r--Rao bound scaling $\propto T^{-1.5}$, compared with the original $\propto T^{-1}$ scaling. 

    As an application, we directly estimate ground-state energy differences $E_{0}-F_{0}$ between distinct Hamiltonians by generalizing the original setting.
    This is done by time-evolving a block-diagonal Hamiltonian which embeds the two target Hamiltonians. We benchmark this direct approach against estimating $E_{0}-F_{0}$ via estimation of $E_{0}$ and $F_{0}$ independently. When preparing exact ground states, we find that direct estimation can reduce $T$ by up to a factor of $2^{2/3}$ at the same shot count per time step as indirect estimation, or alternatively the total shot count can be reduced by up to a factor of $4$ for the same $T$. We find that these improvements decay with the overlap of the ground states $|\langle E_{0}| F_{0}\rangle|$. 
    Lastly, when preparing initial states supported over many energy eigenstates, we identify a practical barrier to advantage with direct estimation.
\end{abstract}

\maketitle

\section{Introduction}
Quantum simulation is expected to be among the first useful applications of quantum computing. 
Energy estimation is central to a broad range of scientific and industrial problems, from the characterization of chemical reaction pathways to the determination of stable molecular and material structures.
However, in many applications in quantum chemistry and condensed matter physics, energy differences such as reaction energies, excitation gaps and conformational energies are of greater interest than absolute energies.
At the same time, without quantum error correction, hardware noise limits the depth of quantum circuits that can be reliably executed.
This motivates the development of quantum algorithms that maximize the extraction of physically relevant information while minimizing the required coherent evolution time.

\Ac{ASpec} \cite{original_ASS_chan} is one such algorithm. 
\ac{ASpec} aims to estimate the energy differences within a Hamiltonian by computing $N_o$ time-evolved Pauli observables using classical shadow estimation \cite{originalclassicalshadowsHuang}. 
These time-evolved observables are then classically post-processed, with their constituent frequencies revealing the targeted energy differences.

The main advantage of \ac{ASpec} over many contemporary quantum algorithms~\cite{LinTong2022,Sugisaki2021BPDE,Sugisaki_2023, Russo_et_al_2021,Shen_et_al_2026,Kanno2025_TN-qpde} is its cheap use of Pauli-basis measurements and a lack of controlled time evolution or ancilla qubits --- which renders it simulator-agnostic. 
A recent implementation of \ac{ASpec} shortened the circuits further by performing time evolution via probabilistic angle interpolation~\cite{Pages2026TEPAIshadow}. 
However, one major drawback of \ac{ASpec} lies in the precision scaling of its classical post-processing: due to its Fourier-based approach, its precision $\epsilon$ scales with the length of the needed time series $T$ as $\epsilon\sim{O}(T^{-1})$. 
The Cram\'{e}r--Rao bound \cite{StoicaNehorai1989} suggests that this scaling is suboptimal.

In this work, we equip \ac{ASpec} with super-resolution methods (root-)MUSIC \cite{originalMUSIC} and ESPRIT \cite{RoyKailath1989ESPRIT}, which can achieve the Cram\'{e}r--Rao bound scaling $\epsilon \sim O(T^{-1.5})$, while retaining the $\mathcal{O}(N_o)$ complexity of the original post-processing.
Related spectral estimation techniques have previously been employed in quantum eigenvalue estimation, including the matrix pencil method~\cite{SteffensEtAl2017,DutkiewiczTerhalOBrien2022}, ESPRIT~\cite{StroeksHelsenTerhal2022}, and off-the-grid compressed sensing~\cite{CastaldoCorni2025}, while theoretical studies have investigated the performance of ESPRIT~\cite{Ding_et_al_2024} and root-MUSIC~\cite{RaoHari1989rootMUSIC,HuberLi2026rootMUSIC}.
Here, we adapt the root-MUSIC performance analysis of Ref.~\cite{RaoHari1989rootMUSIC} to the two-frequency setting to elucidate the dependence of $\epsilon$ on the relevant problem parameters.
Furthermore, we benchmark the performance of MUSIC and ESPRIT against the original \ac{ASpec} post-processing by numerically simulating \ac{ASpec} on a $\mathrm{H}_2\mathrm{O}$ molecule with an imperfect initial state for relatively small $T$. 
In this setup, the target energy gap is poorly separated in frequency space from a neighboring extraneous energy gap of similar intensity. 
We show that, while the original \ac{ASpec} post-processing fails to distinguish the target and extraneous gaps, MUSIC and ESPRIT successfully resolve the target gap and estimate it to within chemical accuracy.

Motivated by \ac{ASpec}, we then investigate a protocol for directly estimating the chemically relevant ground-state energy difference $E_0 - F_0$ between two distinct Hamiltonians $H$ and $K$. Such a protocol was considered in~\cite{Sugisaki2022gradient} for estimating numerical energy gradients.
Unlike the original \ac{ASpec} protocol, this approach requires controlled time evolution, making it comparable, in terms of circuit resources, to the estimation of either $E_0$ or $F_0$ individually.
Restricting ourselves to single-ancilla quantum circuits~\cite{LinTong2022,DingLin2023,DutkiewiczTerhalOBrien2022,YiZhouTakahashi2024,DingEtAlQMEGS2024,Kitaev2002ClassicalAQ, Somma_2019, O’Brien_2019, PhysRevLett.122.140504}, the remainder of this work then addresses the following question:\\

\noindent \textit{For a fixed set of quantum resources, is it advantageous to estimate $E_0-F_0$ directly?} \\

\noindent This is in contrast to estimating $E_0$ and $F_0$ independently and then taking their difference.

To study this, we first derive analytical models in the setting where exact ground-state preparation is possible. 
These models predict the reduction in $T$ --- or alternatively reduction in shot count --- necessary for achieving a given \ac{RMSE} for an unbiased estimator (or when the bias is negligible). 
These results can be directly translated into a reduction of circuit depth or run-time, respectively. 
We then perform numerical experiments to validate these model predictions. 
Lastly, we explore the estimation of $E_0-F_0$ in the setting where exact ground-state preparation is not possible, and highlight a practical barrier for advantage when directly estimating $E_0-F_0$.

The remainder of this manuscript is organized as follows. \Cref{sec:ASS} briefly reviews \ac{ASpec}, including the limitation of its default Fourier-based signal processing. 
\Cref{sec:super_resolution} details the incorporation of super-resolution signal processing methods MUSIC and ESPRIT into \ac{ASpec} and the resulting improvement in the estimation of energy differences. 
\Cref{sec:Hamiltonian_gadget} studies direct energy difference estimation between distinct Hamiltonians, presents its performance bounds over indirect estimation when exact ground states can be prepared, and presents numerical simulations.
\Cref{sec:conclusion} discusses the results and concludes.

Throughout this work, we set $\hbar=1$ and express energies and times in units of hartrees (Ha) and Ha$^{-1}$ respectively.

\section{Algorithmic Shadow spectroscopy}
\label{sec:ASS}
We start by reviewing the original \ac{ASpec} protocol, which provides the baseline for the super-resolution methods introduced in \cref{sec:super_resolution}.
We first explain how classical shadows estimate time-evolved expectation values whose oscillation frequencies encode energy differences, then describe how \ac{ASpec} uses an autocorrelation matrix and Fourier analysis to extract those frequencies --- as well as the resulting resolution limit.

\subsection{Measuring time-evolved expectation values via classical shadow estimation}
The oscillation frequencies of a time-evolved expectation value encode eigenvalue differences of the Hamiltonian.
To make this explicit, we write the initial state in the eigenbasis of $H=\sum_{j=0}^{d-1} E_j \ketbra{E_j}{E_j}$ as $\ket{\psi} = \sum_{j=0}^{d-1}c_j \ket{E_j}$.
For an observable $O$, its time-evolved expectation value is
\begin{equation}\label{eq:time_evolved_expt_value}
S(t) \coloneqq \sandwich{\psi(t)}{O}{\psi(t)} = \sum_{k,l=0}^{d-1} I_{kl}\,\e^{\i\,(E_k - E_l)\,t},
\end{equation}
where the amplitudes are $I_{kl}\equiv c^\star_k c_l \sandwich{E_k}{O}{E_l}$ and the oscillation frequencies are energy gaps $E_k - E_l$.
A gap contributes to $S(t)$ only if the initial state has nonzero support on both eigenstates ($c_k, c_l \neq 0$) and $O$ connects them ($\sandwich{E_k}{O}{E_l} \neq 0$).

Choosing an observable that connects a target pair \textit{a priori} is generally difficult.
\ac{ASpec} addresses this challenge by estimating expectation values for many observables $\{ O_m \}$, so that the relevant frequencies contribute to at least some portion of the signals (the unwanted signals are then filtered out using statistical tests such as a Ljung-Box test~\cite{LjungBox1978, Box01121970}).
Because in shadow estimation \cite{originalclassicalshadowsHuang}, the required number of measurements $N_s$ grows only logarithmically with the number of observables $N_o$, classical shadow estimation renders this strategy practical.

\ac{ASpec} typically uses randomized Pauli measurements, which are compatible with near-term hardware.
Each qubit is measured in a uniformly random single-qubit Pauli basis ($X$, $Y$, or $Z$), and the outcomes provide samples for Pauli-string observables diagonal in the selected basis.
For weight-$q$ Pauli strings, the number of samples required to achieve additive error $\epsilon$ with failure probability $\delta$ scales as~\cite{EvansHarperFlammia2019,originalclassicalshadowsHuang}
\begin{equation}
N_{s}\in\LandauO\left(3^{q}\,\epsilon^{-2}\log(N_{o}/\delta)\right).
\end{equation}
Thus, classical shadows are efficient for local observables, such as the weight-$3$ Pauli strings used in the original \ac{ASpec} benchmarks~\cite{original_ASS_chan}, but become prohibitively expensive for highly non-local observables.
Without prior knowledge of which observables are useful, randomized local measurements remain a practical problem-agnostic strategy.

\subsection{Fourier-based classical signal processing}\label{section:2A2classicalsignalprocessing}
Shot noise and hardware imperfections complicate frequency extraction from noisy time series.
The original \ac{ASpec} protocol~\cite{original_ASS_chan} suppresses noise by diagonalizing a signal autocorrelation matrix before extracting frequencies with Fourier-based post-processing.

Let $\{S_i(t_n)\}_{i=1}^{N_o}$ be the $N_o$ time series recorded at $t_n = n\Delta t$ for $n=0, \dots, N_T-1$, and row-stack them into an $N_o\times N_T$ \emph{data matrix} $D$.
\ac{ASpec} forms the $N_T \times N_T$ temporal \emph{autocorrelation matrix}\footnote{The original ASpec protocol defines the autocorrelation matrix as $C=\tfrac{1}{N_o}D^\top D$. To account for the more general case of a complex time series as used in \Cref{sec:Hamiltonian_gadget}, we change $D^\top$ to $D^\dagger$.} to isolate the physical frequencies from measurement noise:
\begin{equation}\label{eq:autocorrC}
    C = \frac{1}{N_o}\,D^\dagger\,D.
\end{equation}
Because the expectation values of Hermitian observables are real, the signals $\{S_i(t_n)\}_{i=1}^{N_o}$ are real and their spectra are conjugate-symmetric.
Each nonzero physical gap $E_i-E_j$ therefore contributes a pair of frequencies $\pm (E_i - E_j)$.
In the noiseless limit, if the data contain $s$ distinct energy gaps, $C$ has rank\footnote{This assumes that the zero-frequency components, which come from energy differences between the same eigenstate, have been suppressed by standardizing the signals as in \cite{original_ASS_chan}. Otherwise, the rank of $C$ is $2s+1$.} $2s$ (provided that\footnote{Without the temporal smoothing procedure discussed later, this condition also requires that the signal amplitude matrix (\cref{eq:f_equals}) has rank $2s$.} $N_o \geq 2s$ and $N_T \geq 2s$) and the associated eigenvectors are referred to as the \emph{signal subspace}; the remaining eigenvalues are zero (and their eigenvectors define the \emph{noise subspace}).
With noise, for $N_o \geq N_T$, $C$ becomes full-rank, but its signal and noise subspaces can still be separated.

To identify the $c$ dominant energy gaps, \ac{ASpec} extracts the $2c$ eigenvectors of $C$ with the largest eigenvalues.
Projecting onto their span is a truncated principal component analysis that filters shot noise and reduces the dimensionality of the data. \ac{ASpec} then applies an effective \ac{DFT} to these eigenvectors and extracts the frequency peaks.

Although the eigenvector projection mitigates noise, the applied \ac{DFT} still limits frequency resolution.
This is because each eigenvector of $C$ is a linear combination of the measured time series and hence again a signal of length\footnote{Strictly speaking, the signal length is $(N_T-1)\Delta t$. We use the main-text definition for notational convenience.\label{footnote:evolution_time}} $T \coloneqq N_T \Delta t$.
Its \ac{DFT} samples the spectral measure convolved with the Dirichlet kernel of the rectangular window, the main lobe of which has a first-zero half-width equal to the \emph{Rayleigh length}
\begin{equation}\label{eq:DFT_spacing}
\Delta \omega_{\mathrm{R}} = \frac{2 \pi}{T},
\end{equation}
which is the \ac{DFT} bin spacing and the usual resolution scale.

Because hardware coherence time constrains the maximum circuit depth and thus $T$, this Fourier limit makes closely spaced energy levels difficult to resolve.
A method that resolves two frequencies separated by less than $\Delta \omega_{\mathrm{R}}$ is referred to as a \emph{super-resolution} method~\cite{WeilinWenjing2019,Donoho1992,CandesFernandezGranda2014}.

\section{Super-Resolution Algorithmic Shadow Spectroscopy}
\label{sec:super_resolution}
We now integrate super-resolution signal processing methods into \acl{ASpec}.
To overcome \ac{ASpec}'s Fourier resolution limit, we propose to use either Multiple Signal Classification (MUSIC)~\cite{originalMUSIC} or Estimation of Signal Parameters via Rotational Invariance Techniques (ESPRIT)~\cite{RoyKailath1989ESPRIT}.

\subsection{Subspace Projectors and Frequency Extraction}
\label{subsec:super_resolution_introduction}
The autocorrelation matrix $C$ separates the signal and noise subspaces, as described in \cref{section:2A2classicalsignalprocessing}.
While standard \ac{ASpec} projects the data onto the signal subspace and then applies an effective \acf{DFT}, subspace-based super-resolution methods discussed here further exploit the subspace structures to improve frequency resolution.

Suppose the time series contains $s$ distinct physical energy differences.
For real-valued signals, the signal subspace then has dimension $d_s=2s$.
MUSIC selects the $d_s$ eigenvectors of $C$ with largest eigenvalues, $\{v_1,\dots,v_{d_s}\}$, and forms the \emph{signal-subspace projector}
\begin{equation}\label{eq:signal_subspace_projector}
    P_s = \sum_{k=1}^{d_s} v_k\,v_k^\dagger.
\end{equation}
The \emph{steering vector} $\phi(\omega)$ is then parameterized by the continuous frequency $\omega$ as
\begin{equation}\label{eq:steering_vector}
\phi (\omega)=\frac{1}{\sqrt{N_{T}}}\left[1, \ \e^{-\i\,\omega\,\Delta t}, \ \dots, \ \e^{-\i\,\omega (N_T-1)\Delta t}\right]^{\top}.
\end{equation}
True signal steering vectors lie in the signal subspace and are therefore orthogonal to the noise subspace.
The MUSIC algorithm exploits this by constructing the \emph{imaging function} from $P_s$ and $\phi(\omega)$:
\begin{equation}\label{eq:Jimagingfn}
J(\omega)\coloneqq \frac{1}{\left\Vert (\1-P_{s})\phi(\omega)\right\Vert _{2}^{2}},
\end{equation}
where $\1$ denotes the identity.
The imaging function diverges or peaks at the frequencies present in the data matrix $D$.

Instead of evaluating the imaging function \eqref{eq:Jimagingfn} on a dense grid, its denominator can be expressed as a polynomial in $z=\e^{-\i\,\omega\,\Delta t}$. The complex roots of this polynomial can then be used to determine the target frequencies, giving rise to the MUSIC variant known as root-MUSIC~\cite{rootmusic}.

Alternatively, ESPRIT uses the same signal subspace $\{v_1,\dots,v_{d_s}\}$ as MUSIC, but instead extracts frequencies through an algebraic, rotationally invariant generalized eigenvalue problem.
\Cref{appendix:signal_processing} gives the detailed formulation of both methods.

Lastly, extracting the $d_s$ dominant eigenvectors of the noiseless autocorrelation matrix $C$ requires it to have rank at least $d_s$.
Strongly correlated amplitudes $I_{kl}$ in \cref{eq:time_evolved_expt_value}, or an insufficient number of time series can make $C$ rank-deficient. This limits the number of extractable frequencies and can give poorer frequency estimates.
Temporal smoothing \cite{ShanWaxKailath1985} is a procedure which can therefore be applied to $C$ before eigendecomposition. This yields the \emph{smoothed autocorrelation matrix} $C_{\text{sm}}$, which restores the rank and yields sharper, more robust frequency estimates; \cref{appendix:signal_processing} gives further details.

\subsection{Performance Analysis, Scaling\\ and Complexity}
We assess root-MUSIC's precision under hardware constraints using the variance bound for \ac{DOA} estimation~\cite{RaoHari1989rootMUSIC}.
\Cref{appendix:scaling_derivation} translates this bound to time series frequency estimation.

Consider extracting two frequencies $\{\omega_1, \omega_2\}$ from $N_o$ time series.
Under the assumption of uncorrelated spectral amplitudes with equal average intensity $|I|^2$, additive noise\footnote{The derivation in Ref.~\cite{RaoHari1989rootMUSIC} assumes additive white Gaussian noise and random spectral amplitudes. In our setting, the noiseless amplitudes are fixed, and the central limit theorem motivates a Gaussian approximation to the shot noise affecting the estimated expectation values for sufficiently large shot counts. Nevertheless, the resulting noise variances can depend on the observable and the time point, and noise correlations can arise between observables estimated from the same classical shadows. These deviations from white noise are set by the measurement statistics and do not vanish as the shot count increases: the frequency estimates remain asymptotically Gaussian~\cite{lehmann1998theory,vandervaart1998asymptotic}, but their covariance is determined by the actual shot-noise model (for maximum likelihood, by the inverse Fisher information). The analytical expressions therefore predict the single-frequency scaling \cref{eq:music_single_tone} with $T$, which is supported by the numerical experiments in \Cref{sec:Hamiltonian_gadget}. The prefactors, however, are approximate.
} of variance $\sigma^2$, and the high-resolution regime considered in Eq.~(32b) of Ref.~\cite{RaoHari1989rootMUSIC}, the asymptotic \ac{MSE} of the frequency estimate $\hat{\omega}_i$ is given by
\begin{equation}\label{eq:music_guarantee}
\EE\left[(\Delta\omega_i)^2\right]
\approx \chi_i \left[
\frac{6}{N_o}\frac{\sigma^2\Delta t}{T^3|I|^2}
+
\frac{72}{N_o|\omega_1-\omega_2|^2}
\left(\frac{\sigma^2\Delta t}{T^3|I|^2}\right)^2
\right],
\end{equation}
where $\Delta\omega_i\coloneqq\hat{\omega}_i-\omega_i$ and the parameter
\begin{equation}
\chi_i\coloneqq
\frac{(N_T^2-1)(\Delta t)^2}
{12\left\|(\1-P_s)\partial_\omega\phi(\omega_i)\right\|_2^2},
\end{equation}
accounts for the sensitivity of the frequency estimate to perturbations of the signal subspace.
The asymptotic expression is derived in the limit of many independent snapshots, corresponding here to large $N_o$.
In our quantum-measurement setting, we evaluate the MSE by averaging over the shot noise for fixed noiseless time series.

For a single frequency, Eq.~(30b) of Ref.~\cite{RaoHari1989rootMUSIC} instead yields
\begin{equation}\label{eq:music_single_tone}
\EE\left[(\Delta\omega_i)^2\right]
\approx \frac{6}{N_o}\frac{\sigma^2\Delta t}{T^3|I|^2},
\end{equation}
which coincides with the single-frequency Cram\'{e}r--Rao bound \cite{StoicaNehorai1989} under the assumed noise model.
The nominal $1/N_o$ reduction in the MSE assumes the additional time series have comparable signal intensities and independent noise. 
Nevertheless, in the high signal-to-noise regime, the $1/N_o$ scaling of the leading-order MSE can be retained even in the presence of correlations between the estimated observables, provided that their cumulative noise covariance grows at most linearly with $N_o$.

Assuming shot noise is the only source of error in the time series, the noise variance scales inversely with the number of shots per time point\footnote{For a weight-$q$ Pauli string estimated using randomized local Pauli measurements, the variance is bounded by $3^q/N_s$. For fixed $q$, this does not change the scaling with $N_s$.}, $\sigma^2\propto 1/N_s$. Taking the square root of the single-tone MSE in \cref{eq:music_single_tone} yields the \acf{RMSE} scaling
\begin{equation}\label{eq:leading_order_error}
\RMSE(\hat{\omega}_i)\propto\frac{1}{N_s^{1/2}\,T^{3/2}}.
\end{equation}
At fixed $N_s$, $N_o$, and $\Delta t$, the $T^{-3/2}$ scaling improves on the $T^{-1}$ frequency resolution provided by a \ac{DFT} --- and thus the original Fourier-based \ac{ASpec} post-processing.

The estimation of closely spaced frequencies constitutes a more challenging problem.
In \cref{eq:music_guarantee}, both terms depend on the frequency separation through the sensitivity factor $\chi_i$, while the second term exhibits an additional inverse-quadratic dependence on $|\omega_1 - \omega_2|$.
Resolving closely spaced frequencies may therefore require a larger measurement budget or longer evolution times to compensate for the increased sensitivity to noise.
More generally, non-asymptotic error bounds for root-MUSIC in the multi-frequency setting have recently been established by Huber and Li~\cite{HuberLi2026rootMUSIC}, under assumptions including a minimum frequency separation of order $1/T$.
Although \cref{eq:music_guarantee} is restricted to the two-tone setting, it illustrates the interplay between frequency separation, evolution time, and shot noise in super-resolution spectral estimation. While our analysis here has been exclusive to root-MUSIC, we also note that ESPRIT achieves the $T^{-1.5}$ Cram\'{e}r--Rao bound scaling~\cite{RaoHari1989rootMUSIC, Ding_et_al_2024} under suitable assumptions.

\begin{figure*}[t]
    \centering

    \begin{minipage}{0.49\linewidth}
        \centering
        \includegraphics[width=\linewidth]{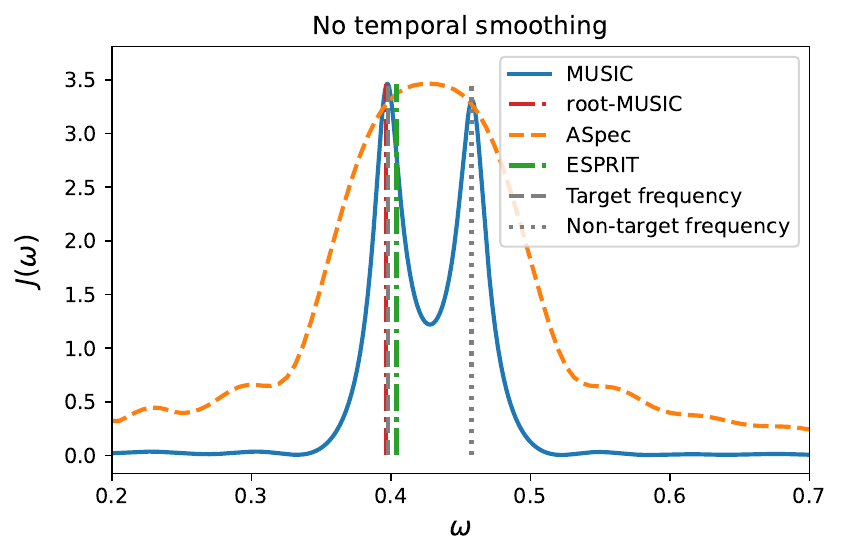}
    \end{minipage}
    \hfill
    \begin{minipage}{0.49\linewidth}
        \centering
        \includegraphics[width=\linewidth]{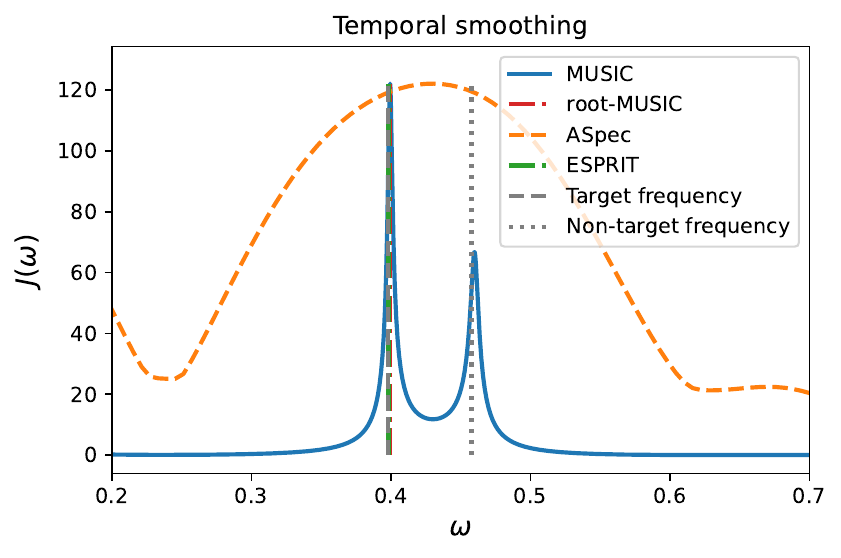}
    \end{minipage}

    \caption{
        Frequency extraction comparison of MUSIC, root-MUSIC, and ESPRIT with original \ac{ASpec} post-processing without (left) and with (right) temporal smoothing.
        The system is a $\mathrm{H}_2\mathrm{O}$ molecule at equlibrium geometry in the STO-3G basis. Simulation parameters are $N_T=200$, $\Delta t=0.5$, $N_s=7000$ with readout error 
        probabilities $\mathbb{P}[0\to1]=0.25$, $\mathbb{P}[1\to0]=0.20$. We use a signal subspace dimension of $\tilde{d}_s=7$. The total signal lengths $T$ represent roughly $6.34$ periods of the target frequency. The MUSIC baseline has been shifted to $0$, and the \ac{ASpec} spectrum has been re-scaled to match the peak height of MUSIC. Without smoothing (left), ESPRIT exhibits a minor estimation deviation owing to the strong readout noise; with smoothing (right), ESPRIT is corrected, and the MUSIC peaks become noticeably sharper. Temporal smoothing, however, worsens the resolution of the original \ac{ASpec} post-processing due to the reduced dimensions of the smoothened autocorrelation matrix. Both super-resolution methods successfully resolve the closely spaced double peak (whose separation is approximately $0.95\Delta \omega_R$) to within chemical accuracy ($\epsilon\sim1.6 \ \mathrm{mHa}$), whereas standard \ac{ASpec} post-processing merges them into a single indistinguishable artifact. The signal subspace eigenvectors have been zero-padded in the \ac{ASpec} post-processing to obtain a denser frequency grid.}
    \label{fig:ASS_measurement_noise_smoothening}
\end{figure*}

Lastly, we compare the computational complexity of the super-resolution methods introduced herein with that of the original ASpec. 
The construction and diagonalization of the original autocorrelation matrix $C$ requires $\mathcal{O}(N_o N_T^2)$ and $\mathcal{O}(N_T^3)$ operations, respectively. 
For signal subspace dimension $d_s$, the subsequent Fourier-based post-processing involves the computation of cross-correlation spectra and the extraction of spectral singular values, with an overall dominant cost of $\mathcal{O}(d_s^3 N_T)$. If the signal subspace eigenvectors are padded with an additional $n_0$ zeros for a finer frequency grid (such as in \cref{fig:ASS_measurement_noise_smoothening}), then this cost becomes $\mathcal{O}(d_s^3 N_T + d^3 n_0).$

MUSIC, root-MUSIC, and ESPRIT share the initial steps of constructing and diagonalizing the autocorrelation matrix, but differ in how they extract the frequencies from the signal subspace.
Evaluating the MUSIC imaging function \eqref{eq:Jimagingfn} on a grid of $n_g$ points requires $\mathcal{O}(n_gN_T^2)$ additional operations.
By contrast, root-MUSIC and ESPRIT avoid the need for a frequency grid, requiring instead an additional $\mathcal{O}(N_T^3)$ and $\mathcal{O}(d_s^2N_T)$ operations respectively.
If temporal smoothing is employed, the direct construction of the smoothed autocorrelation matrix $C_\text{sm}$ described in \Cref{appendix:signal_processing} instead requires $\mathcal{O}(N_oN_T^3)$ operations rather than $\mathcal{O}(N_o N_T^2)$.

Importantly, all these modifications preserve the linear scaling of the classical post-processing with the number of observables $N_o$ at fixed $N_T$. The introduction of super-resolution methods thus retains one of the key computational advantages of \ac{ASpec}, although temporal smoothing may increase the computational cost associated with $N_T$.

\subsection{Numerical Simulation: Water Molecule}
\label{subsec:super_resolution_sims}
We now compare super-resolution methods MUSIC and ESPRIT with the original \ac{ASpec} post-processing by numerically simulating \ac{ASpec} on a $\mathrm{H}_2\mathrm{O}$ molecule at equilibrium geometry. 
We estimate the gap between the ground state and first excited state\footnote{The first excited state within the same particle number and spin-projection sector of the ground state.} by randomly measuring all $N_o=2653$ weight-$q$, $q\leq3$, Pauli strings that preserve the particle-spin number of the target eigenstates. As discussed in Appendix F of Ref.~\cite{original_ASS_chan}, $3$-local Paulis are sufficient to capture these single-electron gaps.

We prepare an equal superposition of the corresponding dominant Slater determinants:
\begin{align}
\ket{\psi(0)} & =\frac{1}{\sqrt{2}}\ket{\tilde{E}_{0}}+\frac{1}{\sqrt{2}}\ket{\tilde{E}_{1}}, \nonumber \\
\ket{\tilde{E}_{0}} & \coloneqq\ket{11111111110000}, \\
\ket{\tilde{E}_{1}} & \coloneqq\ket{11111111100100}. \nonumber
\end{align}
We deliberately omit the corresponding spin-degenerate Slater determinant $\ket{11111111011000}$.
Preparing a pure multi-determinant spin eigenstate, such as a singlet or triplet excited state, requires entangling operations and adds circuit depth.
By contrast, preparing a computational basis state such as $\ket{\tilde{E}_1}$ requires only single-qubit gates.

The resulting $\ket{\psi(0)}$ is spin-contaminated. It has overlap with both singlet and triplet states whose energy separation is governed by the molecular exchange integral.
Resolving this small energy separation therefore estimates the chemically relevant exchange energy while minimizing state-preparation overhead.
The small separation also makes this a stringent test for super-resolution because it challenges standard Fourier methods.

Because the initial state only approximates the target eigenstates, other energy levels contribute weakly and add frequencies to the signal.
Following \ac{ASpec}, we estimate the number of dominant frequencies by choosing a small emperical signal-subspace dimension, $\tilde{d}_s=7$, approximately equal to the number of principal eigenvalues of $C$.

We simulate $N_T=200$ exact time points with shot noise, giving a signal length $T=100$, or about $6.34$ target-frequency periods.
To better test the stability of the introduced super-resolution methods under an additional source of noise, we add asymmetric readout flips with probabilities $\mathbb{P}[0\to1]=0.25$ and $\mathbb{P}[1\to0]=0.20$. This noise attenuates the expectation values and adds a constant offset ($\omega=0)$ to the time-series, introducing a similar effect to that of the gate noise studied in \cite{original_ASS_chan}.
We use $N_s=7000$ shots per time point to compensate for the attenuation.

Figure~\ref{fig:ASS_measurement_noise_smoothening} shows that MUSIC and ESPRIT resolve the target frequency from the nearby spin-excitation frequency, while \ac{ASpec} merges the double peak into one broad feature.
Furthermore, temporal smoothing sharpens the MUSIC peaks and corrects small ESPRIT deviations.
With smoothing, both super-resolution methods estimate the target gap to chemical precision ($\epsilon \sim 1.6\,\mathrm{mHa}$) at simulation times where standard Fourier methods fail.

\section{Estimating energy differences between distinct Hamiltonians}
\label{sec:Hamiltonian_gadget}
The standard version of \ac{ASpec} targets energy differences within the spectrum of a single Hamiltonian. 
Because an observable connecting unknown target eigenstates is generally not known in advance, classical shadows are used as a flexible, problem-agnostic approach.

In this section, we extend the framework of \ac{ASpec} to the determination of energy differences $E_i-F_j$ between \emph{distinct} Hamiltonians $H$ and $K$. 
A non-zero overlap between target eigenstates $\ket{E_i}$ and $\ket{F_j}$ when estimating $E_i-F_j$ suggests a \emph{problem-tailored} observable that avoids sampling a large collection of observables.
This section builds upon ideas introduced in Ref.~\cite{Sugisaki2022gradient}, where $E_0-F_0$ was used for computing numerical energy gradients. For the remainder of this work, root-MUSIC with temporal smoothing is the signal processing method employed for frequency estimation.

\subsection{The Hamiltonian Gadget and Physically Motivated Observables}
%
Let $\{E_i,\ \ket{E_i}\}$ and $\{F_i,\ \ket{F_i}\}$ denote the pairs of eigenvalues and eigenvectors of $H$ and $K$, and assume both Hamiltonians have the same dimension.
For convenience, we define the \emph{Hamiltonian gadget}
\begin{equation}\label{eq:gadget_hamiltonian}
\tilde{H} \coloneqq\left(\begin{array}{cc}
H & 0\\
0 & K
\end{array}\right) =\ketbra{0}{0}\otimes H+\ketbra{1}{1}\otimes K,
\end{equation}
which has eigenvalues $\{E_i,F_i\}$ and corresponding eigenvectors $\{\ket{0}\otimes\ket{E_i},\ \ket{1}\otimes\ket{F_i}\}$.
Suppose we can prepare initial states $\ket{\phi} = \sum_j c_j \ket{E_j}$ and $\ket{\psi} = \sum_j d_j \ket{F_j}$ for $H$ and $K$ separately.
We can therefore initialize the joint state $\ket{\Psi}$
\begin{align}\label{eq:gadget_state}
\ket{\Psi} = \frac{1}{\sqrt{2}} \ket{0} \otimes \ket{\phi} + \frac{1}{\sqrt{2}}\ket{1}\otimes \ket{\psi}
\end{align}
through the replacement of quantum gates with their respective controlled versions.

The Hamiltonian gadget \eqref{eq:gadget_hamiltonian} was not explicitly introduced in \cite{Sugisaki2022gradient}, although the same block-diagonal embedding was considered in \cite{Hasegawa}.
Here, it makes the generalization of energy difference algorithms from a single Hamiltonian to two separate Hamiltonians seamless: if we have an algorithm for estimating energy differences within a Hamiltonian $H$ with initial state $\ket{\phi}$, to obtain energy differences between two Hamiltonians $H$ and $K$ we simply replace $H$ with $\tilde{H}$ \eqref{eq:gadget_hamiltonian} and $\ket{\phi}$ with $\ket{\Psi}$ \eqref{eq:gadget_state}.

To clarify this generalization, let us consider the problem of determining the frequencies $E_i-F_j$ under time evolution produced by the Hamiltonian gadget \eqref{eq:gadget_hamiltonian} and applied to the initial state \eqref{eq:gadget_state}. We require an operator $\tilde{O}$, acting on all qubits, that connects the $\ket{E_i}$ and $\ket{F_j}$ eigenstates. For the ancilla qubit, we use the non-Hermitian transition operator $2\ketbra{0}{1}$ such that $\tilde{O} = 2\ketbra{0}{1} \otimes O = (X + \i\,Y) \otimes O$, where $O$ is a yet-to-be-specified Hermitian operator acting on the system register.
The resulting time-evolved expectation value is
\begin{align}\label{eq:gadget_expectation}
S(t) &= \sandwich{\Psi}{\e^{\i\,\tilde{H}\,t} \tilde{O} \e^{-\i\,\tilde{H}\,t}}{\Psi} \nonumber \\
     &=  \sandwich{\phi}{\e^{\i\,H\,t} O \e^{-\i\,K\,t}}{\psi} \nonumber \\
    &=  \sum_{i,j}c_{i}^\star\,d_{j}\,\sandwich{E_{i}}{O}{F_{j}}\,\e^{\i\,(E_{i}-F_{j})\,t}.
\end{align}
Unlike the real-valued signals in \cref{section:2A2classicalsignalprocessing}, this signal is complex-valued, and its spectrum is therefore not conjugate-symmetric.
Thus, when applying super-resolution subspace methods, the signal-subspace dimension $d_s$ equals the number of distinct frequencies, not twice that number (cf.~\cref{subsec:super_resolution_introduction}).

We now focus on the determination of the ground-state energy difference $E_0-F_0$.
Its frequency appears in the signal only if the amplitude $c_0^\star d_0 \sandwich{E_0}{O}{F_0}$ is nonzero.
For the Hamiltonians considered in this work, we assume the ground states have significant overlap ($\braket{E_0}{F_0} \not\approx 0$). This is a justified assumption in the case where the two Hamiltonians represent the same molecule with different nuclear configurations, as we will consider below.

The non-zero overlap between ground states suggests choosing $O=\1$, the identity operator.
Unlike standard \ac{ASpec}, this choice requires no classical-shadow sampling over many observables; it yields a single complex time-series:
\begin{equation}\label{eq:gadget_signal_final}
S_{\tilde{H}}(t) =  \sum_{i,j}c_{i}^\star d_{j} \braket{E_i}{F_j}\,\e^{\i\,(E_{i}-F_{j})t}.
\end{equation}
Using one time-series also reduces measurement noise.
Indeed, with classical shadows, measuring weight-$q$ Pauli strings gives variance $\sigma^2\sim 3^q/N_s$.
Measuring only $O=\1$, in turn, removes the need to sample many observables, which drops the factor $3^q$ in the variance and also avoids covariances between jointly measured observables.

\subsection{Circuit Implementation and Cost Equivalence}
\begin{figure}[t]
    \centering
    \input{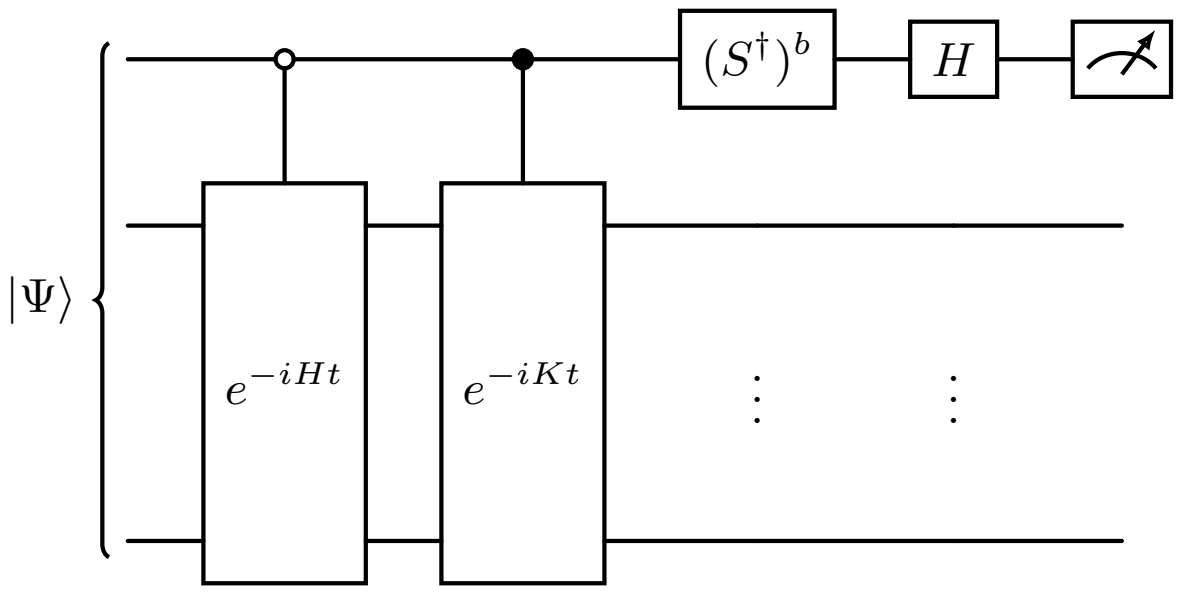}
    \caption{Quantum circuit to compute the complex expectation value in \cref{eq:gadget_signal_final}. Similar constructions were proposed in \cite{Doner_et_al, Mazzola_et_al, Batalhao_et_al, Sugisaki2022gradient}, although only \cite{Sugisaki2022gradient} purposes it for estimating $E_0-F_0$ directly. For the purposes of this work, we ignore the cost of the initialization of $|\Psi \rangle$ and assume the dominant contribution towards the circuit cost comes from the controlled time evolution. The single-qubit gates $H$ and $S$ acting on the ancilla are the Hadamard and phase gates, respectively. Setting $b=0 \ (1)$ evaluates the real (imaginary) component of \cref{eq:gadget_signal_final}. Under any Trotter-Suzuki expansion~\cite{Trotter1959, Suzuki1990}, when the Hamiltonians $H$ and $K$ have the same support in the Pauli basis with merely different coefficients, the controlled and anti-controlled time evolutions can be executed at the computational cost of a single controlled evolution of either individual Hamiltonian~\cite{Sugisaki2022gradient}. We use this to motivate the assumption that time evolution for direct and indirect estimation of energy differences can be done at equivalent circuit depths. Setting $H=0 \ (K=0)$ recovers the circuit for the Loschmidt amplitude $\sandwich{\psi}{\e^{-\i\,K\,t}}{\psi} \ (\sandwich{\phi}{\e^{\i\,H\,t}}{\phi})$ up to state preparation.}
    \label{fig:gadget_circuit}
\end{figure}

The time-series \eqref{eq:gadget_signal_final} can be measured with a modified Hadamard test employing controlled and anti-controlled evolutions for $K$ and $H$, respectively. The corresponding quantum circuit is shown in Fig.~\ref{fig:gadget_circuit}.
For the time evolution, we consider Hamiltonians $H$ and $K$ that share Pauli strings $\{ P_j \}$ but with differing coefficients $\{ v_j \}$, $\{ w_j \}$:
\begin{equation}\label{eq:p2_pauli_decomp}
    H = \sum_j v_j\,P_j, \qquad K = \sum_j w_j\,P_j.
\end{equation}
Such Hamiltonians arise naturally when studying potential energy surfaces (PESs) in quantum chemistry, where nearby molecular geometries typically share an orbital basis and Pauli strings.

Applying both anti-controlled-$\e^{-\i\,H\,t}$ and controlled-$\e^{-\i\,K\,t}$ evolutions in Fig.~\ref{fig:gadget_circuit} for generic Hamiltonians $H$ and $K$ effectively doubles the circuit depth.
However, under the shared Pauli decomposition assumption from \cref{eq:p2_pauli_decomp}, controlled and anti-controlled time evolutions can be combined into a joint Trotter decomposition~\cite{Sugisaki2022gradient}.
Thus, under any Trotter-Suzuki expansion~\cite{Trotter1959, Suzuki1990}, the circuit in Fig.~\ref{fig:gadget_circuit} has the equivalent computational cost as a controlled evolution of either $H$ or $K$ alone, with no coherence-time overhead relative to the controlled evolution of the individual Hamiltonians $H$ and $K$.

Motivated by this, we henceforth treat the unitary that implements time evolution as a black box, and assume that the controlled and anti-controlled time evolutions under $H$ and $K$ can be performed at equivalent circuit depth relative to the controlled evolution of either $H$ or $K$ individually. This may not be the case for more advanced Hamiltonian simulation methods such as those based on linear combinations of unitaries (LCU)~\cite{PhysRevLett.114.090502} or block encodings~\cite{Low2019hamiltonian}.

\subsection{Direct vs.\ Independent Energy-difference Estimation Benchmark}
\subsubsection{Analytical expressions for the single-frequency setting}
We compare the direct estimation of the ground-state energy difference $E_0-F_0$ against the independent estimation of ${E}_0$ and ${F}_0$ followed by taking their difference.
For this purpose, we denote $\widehat{E_0-F}_0$ as the empirical \ac{DE} of $E_0-F_0$, and $\hat{E_0}-\hat{F_0}$ as the empirical \ac{IE} of $E_0-F_0$. 
The time series needed for \ac{DE} can be computed using the circuit in \cref{fig:gadget_circuit} and is the same as the one in \cref{eq:gadget_signal_final}. 
Similarly, the time series containing the frequencies $\{E_0\} \ (\{F_0\})$ for \ac{IE} can be computed using the same circuit as in Fig.~\ref{fig:gadget_circuit} but by setting $K=0 \ (H=0)$ and adjusting the state preparation appropriately. 
The time series generated in the \ac{IE} setting are the so-called Loschmidt amplitudes $S_H(t)$, $S_K(t)$, which are frequently used in single-ancilla quantum phase estimation~\cite{LinTong2022,DingLin2023,DutkiewiczTerhalOBrien2022,YiZhouTakahashi2024,DingEtAlQMEGS2024,Kitaev2002ClassicalAQ, Somma_2019, O’Brien_2019, PhysRevLett.122.140504}
\begin{align}
S_H(t) &= \sandwich{\phi}{\e^{-\i\,H\,t}}{\phi} = \sum_j |c_j|^2 e^{-\i\,E_j\,t}, \label{eq:Loschmidt_H}\\
S_K(t) &= \sandwich{\psi}{\e^{-\i\,K\,t}}{\psi} = \sum_j |d_j|^2 e^{-\i\,F_j\,t}. \label{eq:Loschmidt_K}
\end{align}
The frequencies of the Loschmidt amplitudes \eqref{eq:Loschmidt_H} and \eqref{eq:Loschmidt_K} correspond to energies $\{E_i\}$ and $\{F_j\}$ supported by the respective initial states $|\phi\rangle$ and $|\psi\rangle$.

Using the single-frequency root-MUSIC guarantee from \cref{sec:super_resolution}, we derive the improvement of the \ac{RMSE} for the direct estimate of $E_0-F_0$ over its independent estimation. We assume exact ground-state preparation such that $\ket{\phi}=\ket{E_0}$, $\ket{\psi}=\ket{F_0}$; we refer to this setting as the ``single-frequency setting''. 

Before we analyze the shot-count and time-point savings produced by \ac{DE} relative to \ac{IE}, we define the notation used throughout this analysis to ensure a fair comparison between the two approaches. The total number of time points used in the \ac{DE} and \ac{IE} protocols are $N_T^D$ and $N_T^I$ respectively. At each time point, the number of shots for each separate circuit considered in the \ac{DE} and \ac{IE} protocols are $N_s^D$ and $N_s^I$. Hence, the total number of shots employed in the \ac{DE} and \ac{IE} protocols are 
\begin{equation}
    N_\text{total}^D = 2 N_s^D N_T^D, \qquad N_\text{total}^I=4N_s^I N_T^I,
\label{eq:total_shot_budgets}
\end{equation}
where the factor of $2$ common to both \ac{DE} and \ac{IE} is due to the estimation of the real and imaginary parts of the time series, and the extra factor of $2$ of \ac{IE} is due to the consideration of two time series (Eqs.~\eqref{eq:Loschmidt_H} and \eqref{eq:Loschmidt_K}) instead of the single one \eqref{eq:gadget_signal_final} of \ac{DE}. 

We will consider three types of comparisons:
\begin{enumerate}
    \item{We fix the total shot budget (i.e., $N_\text{total}^D = N_\text{total}^I$) and the total number of time points (i.e., $N_T^D = N_T^I$). Hence, from \cref{eq:total_shot_budgets}, $N_s^D = 2 N_s^I$, i.e., we have twice as many shots per circuit for \ac{DE} as for \ac{IE}\@. Then, we determine by how much the \ac{RMSE} produced by \ac{DE} is lower than that achieved by \ac{IE}.}
    \item{We fix the number of shots per time point (i.e., $N_s^D = 2N_s^I$) and demand that \ac{DE} and \ac{IE} attain the same \ac{RMSE}\@. Then, we determine by how much \ac{DE} reduces the number of time points with respect to \ac{IE}.}
    \item{We fix the total number of time points (i.e., $N_T^D = N_T^I$) and demand that \ac{DE} and \ac{IE} attain the same \ac{RMSE}\@. Then, we determine by how much \ac{DE} reduces the number of shots with respect to \ac{IE}.}
\end{enumerate}

In all cases, the ratio between the \ac{RMSE}s produced by \ac{IE} and \ac{DE} can be expressed (see \cref{appendix:RMSE_amplification_derivation} for a derivation) as
\begin{equation}\label{eq:RMSE_amplification_full}
\frac{\RMSE(\hat{E_0}-\hat{F_0})}{\RMSE(\widehat{E_0-F_0})} \approx \frac{\sqrt{2} \ |\braket{E_0}{F_0}|}{\sqrt{2-|\braket{E_0}{F_0}|^2}} \times \sqrt{\frac{N_s^D}{N_s^I}} \times \left(\frac{T_D}{T_I}\right)^{3/2},
\end{equation}
where we have defined the total evolution times\footnote{As mentioned in \cref{footnote:evolution_time}, the actual total evolution times are $T_D\coloneqq (N_T^D -1 ) \Delta t$ and $T_I\coloneqq (N_T^I -1) \Delta t$.}
\begin{equation}
    T_D\coloneqq N_T^D \Delta t, \qquad T_I\coloneqq N_T^I \Delta t.
\label{eq:total_evolution_times}
\end{equation}

We use the same $\Delta t$ for \ac{DE} and \ac{IE} in the single-frequency setting. In typical frequency estimation, one must ensure the Shannon-Nyquist sampling criterion is satisfied \cite{SN_theorem_Ogura, SN_theorem_Nyquist, SN_theorem_Shannon}. In the single-frequency setting, this amounts to satisfying the conditions
\begin{align}
\Delta t E_0 \in [-\pi, \pi), \label{eq:SN_single_frequency_E} \\
\Delta t F_0 \in [-\pi, \pi), \label{eq:SN_single_frequency_F} \\
\Delta t (E_0-F_0) \in [-\pi, \pi). \label{eq:SN_single_frequency_difference}
\end{align}
However, as discussed in \cref{appendix:SN_single_frequency}, only \cref{eq:SN_single_frequency_difference} needs to be satisfied when estimating frequency differences between time series containing a single frequency --- as aliasing in the \ac{IE} setting preserves the difference between $E_0$ and $F_0$. Therefore, without loss of generality, we use the same $\Delta t$ for \ac{DE} and \ac{IE} in the single-frequency setting.

Let us consider the first comparison, in which both the total shot budget and the total number of time points are fixed across \ac{DE} and \ac{IE}\@. Setting $N_s^D = 2 N_s^I$ and $N_T^I = N_T^D$ in \cref{eq:RMSE_amplification_full} gives
\begin{align}\label{eq:RMSE_amplification}
\frac{\RMSE(\hat{E_0}-\hat{F_0})}{\RMSE(\widehat{E_0-F_0})} \approx \frac{2 \ |\braket{E_0}{F_0}|}{\sqrt{2-|\braket{E_0}{F_0}|^2}}.
\end{align}

We can attribute the overall factor of $2$ improvement for the \ac{DE} \ac{RMSE} in \cref{eq:RMSE_amplification} to two sources (i) a factor of $\sqrt{2}$ improvement from only needing to estimate a single parameter $\widehat{E_0 - F}_0$ (i.e., there is no accumulation of error from estimating two parameters $\hat{E}_0$, $\hat{F}_0$), and (ii) another factor of $\sqrt{2}$ due to a smaller noise variance on $S_{\tilde{H}}(t)$ as the shot budget is no longer split between two time-series. We see \cref{eq:RMSE_amplification} predicts the advantage provided by \ac{DE} over \ac{IE} decays as a function of the ground-state overlap $|\braket{E_0}{F_0}|$. For seemingly similar ground states, $|\braket{E_0}{F_0}|\approx 1$, the \ac{DE} improves the RMSE by a factor of at most $2$.

Let us now consider the second comparison in which the number of shots per circuit is fixed. Our goal is to determine by how much the maximum evolution time is reduced by \ac{DE} relative to \ac{IE} for a given target \ac{RMSE}\@. Setting the left-hand-side of \cref{eq:RMSE_amplification_full} to unity, replacing $N_s^D/N_s^I =2$ on the right-hand side, and solving for $T_I/T_D$ yields
\begin{equation}\label{eq:T_amplification}
\frac{T_I}{T_D} \approx \left[ \frac{2 \ |\braket{E_0}{F_0}|}{ \sqrt{2-|\braket{E_0}{F_0}|^2}} \right]^{2/3}.
\end{equation}
We see again that, for sufficiently similar ground states (i.e., $|\braket{E_0}{F_0}|\approx 1$), the simulation time $T$ can be reduced by up to a factor of approximately $1.6$.
Upon considering a $k$th-order Trotter-Suzuki expansion~\cite{Trotter1959, Suzuki1990}, the corresponding circuit depth ratio is $(T_I/T_D)^{1+1/k} = 2^{2(k+1)/3k}$.
For the case of qDRIFT~\cite{PhysRevLett.123.070503}, which is particularly relevant for molecular Hamiltonians in the early fault-tolerant regime, $k=1$ and the depth reduction factor is $2^{4/3} \approx 2.52$.
This advantage then decays as a function of $|\braket{E_0}{F_0}|$.

For the third comparison, in which the circuit depth and total number of time points are fixed for a given target RMSE, setting $T_D=T_I$ in \eqref{eq:RMSE_amplification_full} and solving for $N_\text{total}^I/N_\text{total}^D = 2N_s^I/N_s^D$ gives
\begin{equation}\label{eq:Ns_amplification}
\frac{N_\text{total}^I}{N_{\text{total}}^D} \approx \left[ \frac{2 \ |\braket{E_0}{F_0}|}{ \sqrt{2-|\braket{E_0}{F_0}|^2}} \right]^{2}.
\end{equation}
For $|\braket{E_0}{F_0}|\approx 1$ we see a reduction in the total shot-count by up to a factor of $4$, which again decays with $|\braket{E_0}{F_0}|$.

\Cref{eq:RMSE_amplification,eq:Ns_amplification,eq:T_amplification} are based on the root-MUSIC performance guarantee Eq.~\eqref{eq:music_guarantee} for the single-frequency setting. \Cref{eq:music_guarantee} matches the Cram\'{e}r--Rao bound under certain assumptions, two of which are circular Gaussian noise and no temporal smoothing. However, the numerical experiments we perform in the next subsection use binomial noise from a Hadamard test, as well as the temporal smoothing technique. Thus equation \cref{eq:music_guarantee} is only an approximation of the true problem specific Cram\'{e}r--Rao bound. Rectifying these discrepancies would allow one to restate \cref{eq:RMSE_amplification,eq:Ns_amplification,eq:T_amplification} as the optimal advantage that an unbiased \ac{DE} estimator could achieve over \ac{IE} (up to state preparation).

\subsubsection{Numerical experiments for the single-frequency setting}
\begin{figure}[tb]
    \centering
    \includegraphics[width=\linewidth]{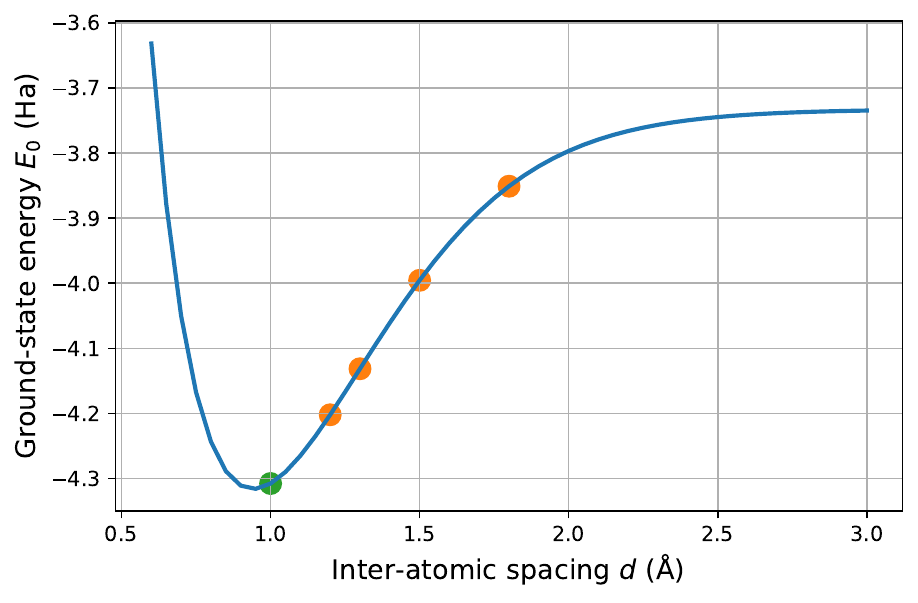}
    \caption{Potential energy surface of the H-8 chain as a function of inter-atomic spacing $d$. The reference geometry ($d_H=1.0\,\text{\AA}$) corresponding to Hamiltonian $H$ is marked in green, and comparison geometries ($d_K \in \{1.2, 1.3, 1.5, 1.8\}\,\text{\AA}$) giving rise to Hamiltonian $K$ are marked in orange. For our numerical experiments, we compute the difference between the ground-state energies of Hamiltonians $H(d_H)$ and $K(d_K)$ for the aforementioned values of $d_H$, $d_K$.}
    \label{fig:H8_PE_surface}
\end{figure}

We now perform numerical experiments to validate the analytical predictions made by \cref{eq:RMSE_amplification,eq:T_amplification,eq:Ns_amplification}. Our system of choice for these experiments is a Hydrogen-8 chain (in the STO-3G basis), formed by placing adjacent Hydrogen atoms with an inter-atomic spacing for a Hamiltonian $H$ labelled by $d_H$. Such a system is chosen as the inter-atomic spacing allows for a direct way to tune $|\braket{E_0}{F_0}|$ between Hamiltonians $H(d_H)$ and $K(d_K)$, as well as to maintain the assumption \eqref{eq:p2_pauli_decomp} on the Pauli decompositions of $H(d_H)$ and $K(d_K)$. The potential energy surface of the Hydrogen-8 chain as a function of inter-atomic spacing $d$ is shown in \Cref{fig:H8_PE_surface}. For our numerical experiments, we fix the Hamiltonian $H$ at $d_H=1.0 \text{\AA}$ (in green in \Cref{fig:H8_PE_surface}) and vary $K$ as a function of $d_K$ (in orange in \Cref{fig:H8_PE_surface}).

\begin{figure*}[t]
    \centering

    \begin{minipage}{0.49\linewidth}
        \centering
        \includegraphics[width=\linewidth]{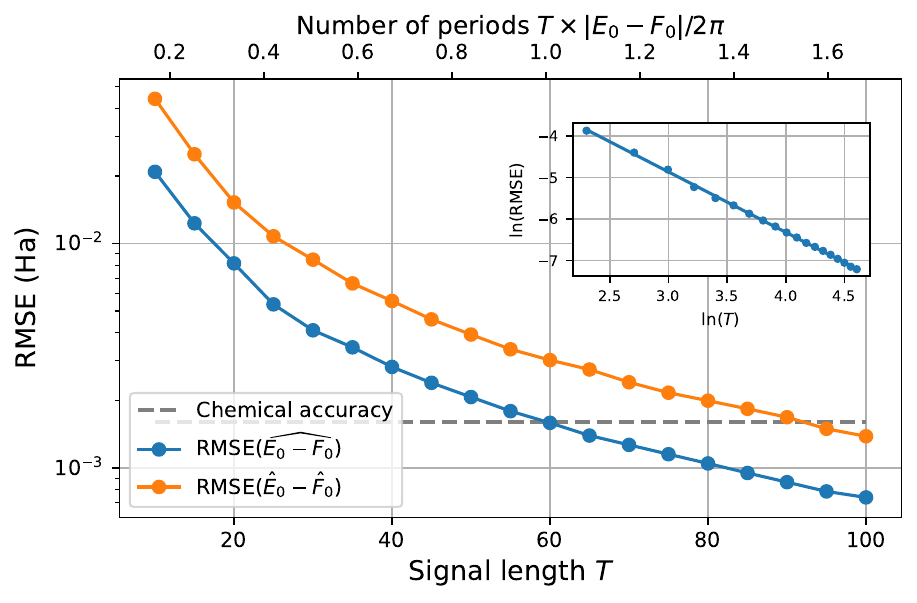}
    \end{minipage}
    \hfill
    \begin{minipage}{0.49\linewidth}
        \centering
        \includegraphics[width=\linewidth]{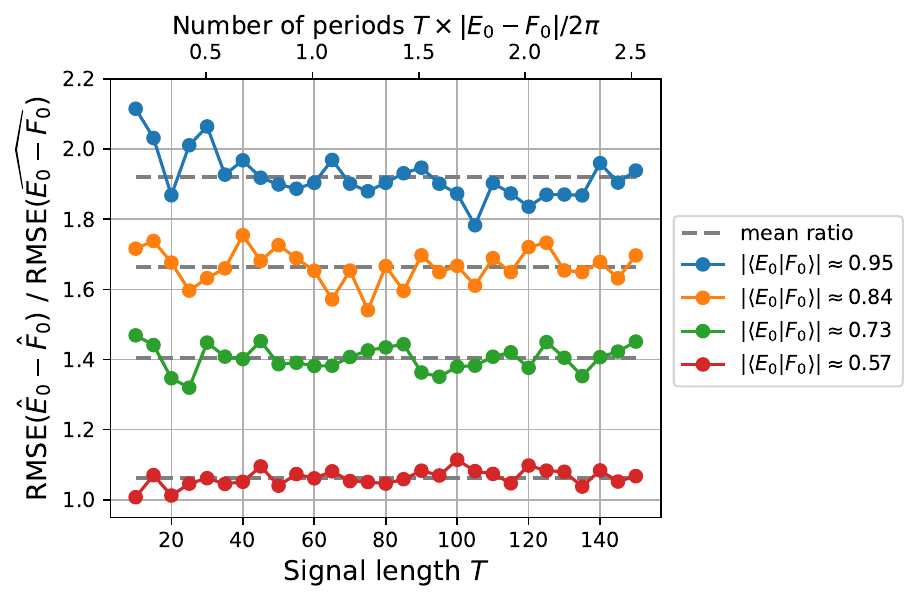}
    \end{minipage}

    \caption{\textbf{Left:} \ac{RMSE} as a function of $T$ for \ac{DE} vs.\ \ac{IE} at geometries $(d_H, d_K) = (1.0, 1.2)$. The inset confirms the approximate $T^{-3/2}$ power-law decay for the \ac{DE} with a gradient of approximately $ -1.46$. The \ac{RMSE} of \ac{DE} achieves chemical precision at $T_D\approx 60$, while \ac{IE} requires $T_I\approx 92$, yielding a signal length reduction of approximately $ 1.53$, compared to the predicted reduction from \cref{eq:T_amplification} of approximately $ 1.49$. \textbf{Right:} The ratio of the \ac{IE} \ac{RMSE} to the \ac{DE} \ac{RMSE} as a function of $T$ for varying geometric separations (from top to bottom: $d_K \in \{1.2, 1.3, 1.5, 1.8\}$). The ratios stay approximately independent of $T$. As the overlap drops, the \ac{DE} advantage decays, becoming almost negligible for the case of $|\braket{E_0}{F_0}| \approx 0.57$. The parameter values common to all simulations are $\Delta t = 0.5$, $N_s^D= 2N_s^I= 15$, $N_e = 2000$, where $N_e$ is the number of estimates used to construct each \ac{RMSE}\@. All simulations use exact time evolution and sample from the circuit in \cref{fig:gadget_circuit}. The top axis of both plots is represented in terms of periods of the target frequency $|E_0 - F_0|$ at geometry $(d_H , d_K ) = (1.0, 1.2)$.}
    \label{fig:RMSE_vs_T}
\end{figure*}

The result of our first numerical experiment, which investigates \cref{eq:RMSE_amplification,eq:T_amplification}, is shown in \cref{fig:RMSE_vs_T}. For a particular $(d_H,d_K)$, we fix the total shot-counts $N_\text{total}^I$, $N_\text{total}^D$ for various values of $T$, and compute the corresponding \ac{RMSE}s. Each time point $T$ estimates $\widehat{E_0-F}_0$ and $\hat{E}_0-\hat{F}_0$ at a count of $N_e=2000$ times.

\Cref{fig:RMSE_vs_T} (left) shows the \ac{RMSE} as a function of $T$ for $(d_H,d_K)=(1\text{\AA},1.2\text{\AA})$, which corresponds to ground-state overlap $|\braket{E_0}{F_0}|\approx 0.95$. The advantage in the simulation time $T$ provided by \ac{DE} when computing the \ac{RMSE} to chemical accuracy is $\hat{T}_I/\hat{T}_D \approx 1.53$, compared to the predicted value provided by \cref{eq:T_amplification} of $T_I/T_D \approx 1.49$.

\Cref{fig:RMSE_vs_T} (right) plots $\text{\ac{RMSE}}(\hat{E}_0-\hat{F}_0)/\text{\ac{RMSE}}(\widehat{E_0-F}_0)$ as a function of $T$ for various $(d_H,d_K)$. As predicted by \cref{eq:RMSE_amplification}, the amplification of the \ac{RMSE} for \ac{DE} approaches $2$ as $|\braket{E_0}{F_0}|\to 1$, demonstrating the correct predicted behavior despite the Gaussian noise assumption used to derive \cref{eq:music_single_tone}.

\begin{figure*}[t]
    \centering

    \begin{minipage}{0.49\linewidth}
        \centering
        \includegraphics[width=\linewidth]{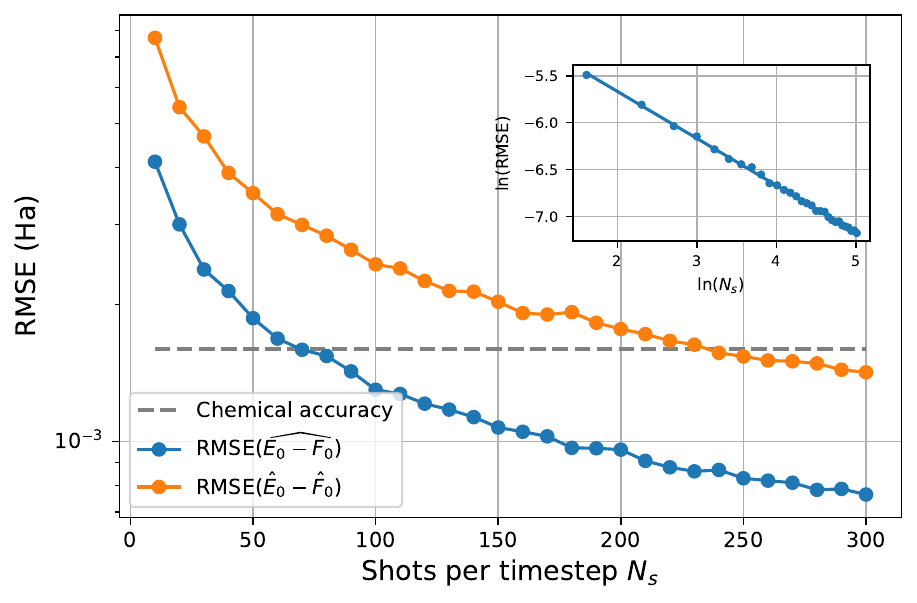}
    \end{minipage}
    \hfill
    \begin{minipage}{0.49\linewidth}
        \centering
        \includegraphics[width=\linewidth]{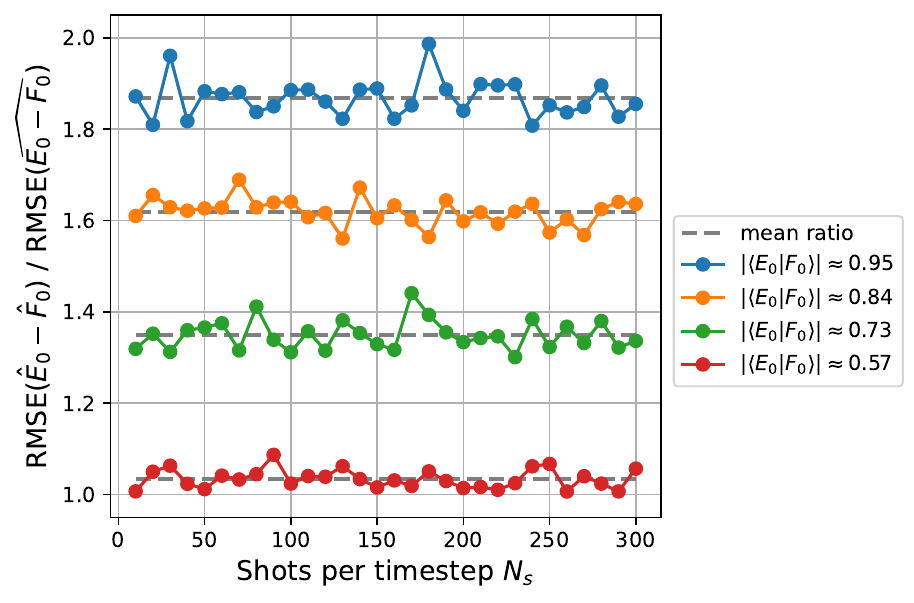}
    \end{minipage}

    \caption{\textbf{Left:} \ac{RMSE} as a function of total shots per time point $N_s=N_s^D=2N_s^I$ for \ac{DE} vs.\ \ac{IE} at $(d_H, d_K) = (1.0, 1.2)$. The total shot count for \ac{DE} and \ac{IE} are thus $N_sN_T$. The inset confirms the $N_s^{-1/2}$ decay for \ac{DE} with a gradient of approximately $-0.50$. The \ac{DE} achieves chemical precision at approximately $ 69$ total shots per time step, while \ac{IE} requires approximately $ 235$ shots. This yields a total shot count reduction by a factor of approximately $ 3.4$, compared to the predicted reduction from \cref{eq:Ns_amplification} of approximately $3.29$. \textbf{Right:} The advantage ratio as a function of $N_s$ for varying geometric separations, again showing the decay of advantage as overlap decreases. The ratios stay approximately constant as a function of $N_s$. The parameter values common to all simulations are: $\Delta t = 0.5$, $N_T=70$, $N_e = 2000$.}
    \label{fig:RMSE_vs_Ns}
\end{figure*}

The result of our second numerical experiment, which investigates \cref{eq:Ns_amplification}, is shown in \Cref{fig:RMSE_vs_Ns}. For this experiment, we now fix the total length of each time series such that $T_I=T_D$ and compute the \ac{RMSE}s as a function of total shots per time point $N_s = 2N_s^I = N_s^D$ for each approach. Again, we use $N_e=2000$ estimates of $E_0-F_0$ for both \ac{DE} and \ac{IE}.

\Cref{fig:RMSE_vs_Ns} (left) shows the RMSE as a function of the shots per time point again at $(d_H,d_K)=(1\text{\AA},1.2\text{\AA})$. We see a notable reduction in the shot count per time point needed to achieve an RMSE corresponding to chemical accuracy, specifically a factor of approximately $3.41$, compared to the reduction predicted by \cref{eq:Ns_amplification} of approximately $3.29$.

\Cref{fig:RMSE_vs_Ns} (right) plots $\text{\ac{RMSE}}(\hat{E}_0-\hat{F}_0)/\text{\ac{RMSE}}(\widehat{E_0-F}_0)$ this time as a function of $N_s$, while varying $|\braket{E_0}{F_0}|$. We see the same predicted behavior again, as the \ac{DE} advantage approaches $2$ as $\left|\braket{E_0}{F_0}\right|\to 1$.

\subsubsection{Imperfect Initial States}
\begin{figure*}[tb]
    \centering
    \includegraphics[width=\linewidth]{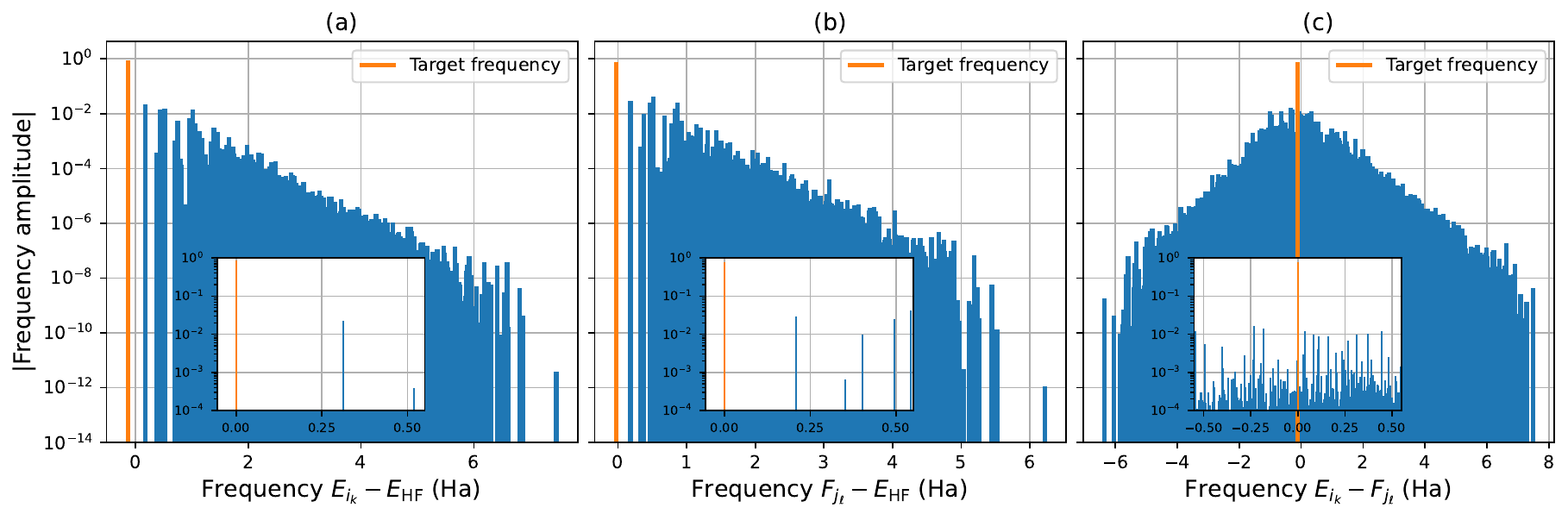}
    \caption{\textbf{(a)} Amplitude vs.\ frequencies of $\sandwich{\text{HF}}{\e^{-\i\,H\,t}}{\text{HF}}$ on the H-8 chain. \textbf{(b)} Amplitude vs.\ frequencies of $\sandwich{\text{HF}}{\e^{-\i\,K\,t}}{\text{HF}}$ on the H-8 chain. \textbf{(c)} Amplitude vs.\ frequencies of $\sandwich{\text{HF}}{\e^{\i\,H\,t}\e^{-\i\,K\,t}}{\text{HF}}$ on the H-8 chain. The insets show the region around each target frequency (each target frequency has been shifted to zero for the inset). For (a), (b) there is a clear separation of the target frequencies $E_0$, $F_0$ from extraneous frequencies. This separation does not necessarily hold for $E_0-F_0$ in (c). The energies of Hamiltonians $H$ and $K$ have each been shifted by the Hartree-Fock energy of Hamiltonian $H$. After shifting, the ground-state energies are $E_0\approx -0.133$ and $F_0\approx -0.028$. The next supported energy eigenstates have energies $E_{i_1}\approx0.180$ and $F_{j_1}\approx0.181$. The Hartree-Fock states have ground state overlap $\braket{E_0}{\text{HF}}\approx 0.93$ and $\braket{F_0}{\text{HF}}\approx 0.88$. The Hamiltonian geometries are $(d_H, d_K) = (1.0, 1.2)$.}
    \label{fig:amplitudes_vs_frequencies}
\end{figure*}
\begin{figure*}[tb]
    \centering
    \includegraphics[width=\textwidth]{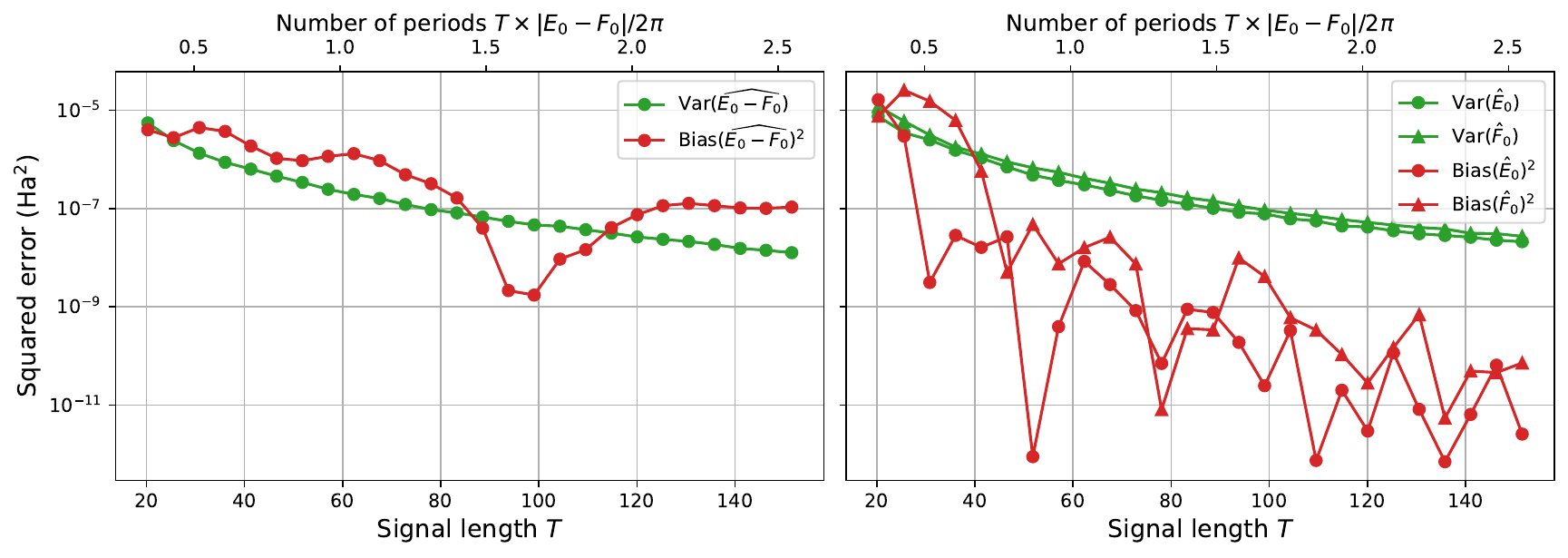}
    \vspace{0.3cm}
    \includegraphics[width=0.51\textwidth]{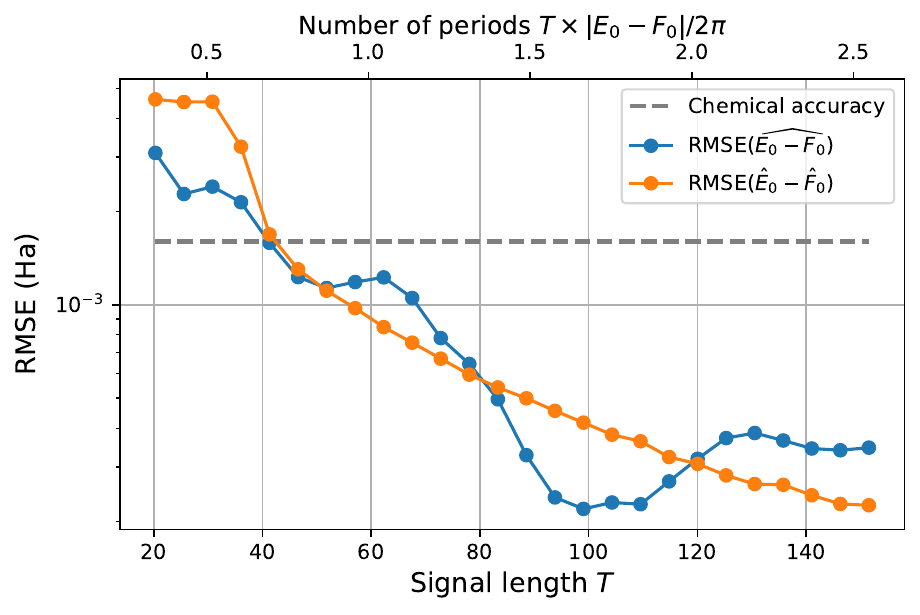}
    \caption{\textbf{Top-left:} Variance and squared bias of \ac{DE} as a function of $T$ for the Hartree-Fock initial state for the H-8 chain at $(d_H,d_K)=(1.0,1.2)$. The bias is computed as the mean of the signed errors. We can see that the contribution of the bias is non-negligible. 
    \textbf{Top-right:} Variance and squared bias of \ac{IE} as a function of $T$ for the Hartree-Fock initial state again at $(d_H,d_K)=(1.0,1.2)$. We can see that the contribution of the bias is initially non-negligible; however, it decays with $T$ and eventually becomes negligible. 
    \textbf{Bottom:} The \ac{RMSE}s for \ac{DE} and \ac{IE} are given by the data from the above two panels. 
    When $T$ becomes sufficiently large, the bias of the \ac{IE} estimator becomes negligible, and the \ac{RMSE} follows a clean power-law decay. 
    For the \ac{DE} setting, the bias remains non-negligible, which leads to an unpredictable decay of the RMSE\@. This unpredictability leads to regions where \ac{DE} is not necessarily advantageous over \ac{IE}\@. We repeated the numerical experiment shown here in \cref{appendix:bias_dependence} and demonstrated that the \ac{DE} bias decays as the separation around $E_0-F_0$ is increased. Furthermore we found the bias is independent of the noise. We thus attribute the stronger \ac{DE} bias at least in part to the poor separation of $E_0-F_0$ from extraneous frequencies. The parameters common to both numerical experiments are $\Delta t=0.35$, $N_s^D=2N_s^I=200$, $N_e=2000$. We use a root-MUSIC signal subspace dimension of $\tilde{d}_s=1$ in order to estimate the most dominant frequency of each time series.}
    \label{fig:Variance_bias_RMSE_messy_initial_state}
\end{figure*}

So far, we have studied the advantage provided by \ac{DE} when exact ground state preparation is possible, however, one cannot always prepapre these states in practice. Therefore, we now repeat the numerical experiment corresponding to the left-hand panel of \Cref{fig:RMSE_vs_T}, but with the Hartree-Fock initial state $\ket{\text{HF}}$ such that $\ket{\phi}=\ket{\psi}=\ket{\text{HF}}$. The Hartree-Fock state is a suitable choice of initial state here as it can be prepared efficiently and has strong ground state overlaps $\braket{E_0}{\text{HF}}\approx0.93$, $\braket{F_0}{\text{HF}}\approx 0.88$ while also sharing weight with many excited states throughout the spectra of $H$ and $K$.

To better visualize these weights, \Cref{fig:amplitudes_vs_frequencies} shows the amplitude vs.\ frequency content of the time series used for \ac{IE} and \ac{DE} i.e.\ for \cref{eq:Loschmidt_H,eq:Loschmidt_K,eq:gadget_signal_final}. For \ac{IE}, we can see a clean separation between target frequencies $E_0$, $F_0$ and extraneous frequencies $E_i$, $F_j$ introduced by the imperfect initial state. The frequency content for \ac{DE} however is made up of all energy differences $E_i-F_j$ supported by the initial-state weights $c_i$, $d_j$ and for which $\braket{E_i}{F_j}\neq0$. It is clear from \Cref{fig:amplitudes_vs_frequencies} that the separation of the target frequencies $E_0$, $F_0$ from their respective extraneous frequencies in the \ac{IE} setting does not carry over to the separation of the target frequency $E_0-F_0$ from extraneous frequencies $E_i - F_j$ in the \ac{DE} setting.

In our numerical experiment, we choose a suitable time step $\Delta t$ such that \cref{eq:SN_single_frequency_E,eq:SN_single_frequency_F,eq:SN_single_frequency_difference} are satisfied. This is in contrast to the single-frequency setting where only \cref{eq:SN_single_frequency_difference} needed to be satisfied. We do this to avoid aliasing excited state frequencies $E_i$, $F_j$, $i,j\neq0$ and to give a fair comparison between the \ac{DE} and \ac{IE} settings.

\Cref{fig:Variance_bias_RMSE_messy_initial_state} shows the results of our numerical experiment. In the top panels, we decompose the \ac{RMSE} in terms of the variance and bias as
\begin{equation}\label{eq:RMSE_decomposition_main}
\ac{RMSE}(\hat{\omega}_i) = \sqrt{\Var(\hat{\omega}_i) + \text{Bias}(\hat{\omega}_i)^2},
\end{equation}
for a frequency estimate $\hat{\omega}$. 
The bottom panel shows the \ac{RMSE} for \ac{DE} and \ac{IE} as was plotted in the left-hand panel of \cref{fig:RMSE_vs_T}. 

In the top panels, one can see that the variances clearly follow the previously observed power-law decay in \cref{fig:RMSE_vs_T}. 
However, one can see different behavior exhibited by the bias. 
For the \ac{IE} setting, the contribution from the bias is initially comparable to that of the variance. 
As $T$ increases, the \ac{IE} bias drops several orders of magnitude, and its contribution essentially becomes negligible relative to the variance. The same behavior is not observed in the \ac{DE} setting.

As $T$ increases in the \ac{DE} setting, the bias maintains a contribution comparable to that of the variance. The effect of this can then be seen in the bottom panel of \cref{fig:Variance_bias_RMSE_messy_initial_state}. Once $T$ becomes sufficiently large, the \ac{RMSE} for \ac{IE} follows the predicted power-law decay. The \ac{RMSE} for \ac{DE}, however, remains unpredictable, and we see little advantage provided by \ac{DE} in order to achieve an \ac{RMSE} corresponding to chemical accuracy. Furthermore, as $T$ increases, there are regions where attempting to estimate $E_0-F_0$ directly offers a clear \textit{disadvantage} over \ac{IE}.

In order to better understand the origin of the \ac{DE} bias, we repeated the numerical experiment of this subsection in \cref{appendix:bias_dependence}, but with \ac{DE} frequencies such as to provide better separation around $E_0-F_0$ (while keeping all frequency amplitudes unchanged). We found that the \ac{DE} bias was independent of shot noise, and as the minimum separation increased, the \ac{DE} bias grew weaker. We therefore attribute the strength of the \ac{DE} bias in part to the poor separation of $E_0-F_0$ in frequency space. This bias could also be partially attributed to poor model order selection, as we chose an empirical signal subspace dimension of $\tilde{d}_s=1$. A further investigation into the relationship between bias and model order selection is not done here. 

In brief, we observe a practical limitation of attempting to estimate $E_0-F_0$ directly for imperfect initial states: the mixing of energy differences $E_i-F_j$ in \ac{DE} time-series means that any separation that $E_0$ and $F_0$ may have possessed in the \ac{IE} setting no longer necessarily carries over to the \ac{DE} setting. As the bias --- and thus attainable accuracy in frequency estimation --- depends upon this separation, the advantage gained from \ac{DE} with imperfect initial states is not necessarily guaranteed, even for relatively large $\left|\braket{E_0}{F_0}\right|$.

\section{Discussion and conclusion}
\label{sec:conclusion}
In this work, we have made two contributions. 
First, for an evolution time $T$, we improved the frequency estimation accuracy of the \ac{ASpec}~\cite{original_ASS_chan} classical post-processing beyond the original $O(T^{-1})$ scaling. This was achieved by integrating it with (root-)MUSIC and ESPRIT, which can attain the $O(T^{-1.5})$ Cram\'{e}r--Rao bound scaling while retaining the original $\mathcal{O}(N_o)$ complexity in the number of observables $N_o$.
Second, we studied the potential advantage direct estimation offers over indirect estimation for the ground-state energy difference $E_0-F_0$ between Hamiltonians $H$ and $K$ with single-ancilla quantum phase estimation.

To test the improvement of (root-)MUSIC and ESPRIT over the original \ac{ASpec} post-processing (\Cref{sec:super_resolution}), we performed a numerical simulation of \ac{ASpec} on a $\mathrm{H}_2\mathrm{O}$ molecule to extract the energy difference between the ground state and the first excited state within the spin-particle sector of the ground state. We found a significant improvement in the \ac{ASpec} resolution. Our experiment included a model for relatively strong measurement noise in the simulation to demonstrate the robustness of the introduced methods to biased noise --- similarly to the study of gate noise in Ref.~\cite{original_ASS_chan} --- as well as to demonstrate how MUSIC and ESPRIT are enhanced by temporal smoothing.

Regarding the generalization of \ac{ASpec} to determining energy differences between eigenstates of two different Hamiltonians (\Cref{sec:Hamiltonian_gadget}), our work builds upon Ref.~\cite{Sugisaki2022gradient}, although we employ the subspace method MUSIC for determining phases rather than Bayesian inference. 
In Ref.~\cite{Sugisaki2022gradient}, Bayesian phase-difference estimation was used to compute eigenenergy differences directly to estimate numerical energy gradients.
In turn, we consider Hamiltonians separated further apart along the potential energy surface. 
We also quantify the advantage over indirect estimation for exact ground-state preparation and find that it decreases with the ground-state overlap between Hamiltonians.

We extended this comparative analysis of direct (\ac{DE}) and indirect (\ac{IE}) estimation of ground-state energy differences to the scenario where the ground states are prepared only approximately. 
We found a considerable deterioration and greater unpredictability of the advantage of \ac{DE} over \ac{IE} relative to the idealized scenario of perfect ground-state preparation. We attribute this behavior at least in part to the fact that the separation of the target frequency from the remaining frequencies in the \ac{IE} spectra did not carry over to the \ac{DE} setting.
Poor frequency separation is a fundamental barrier in frequency estimation and directly affects the stability of the problem~\cite{Frequency_separation_1,Frequency_separation_2,Frequency_separation_3}. This manifested itself in the numerical experiment where we investigated the behavior of the \ac{RMSE} as a function of $T$ and found a non-negligible contribution from the bias in the \ac{DE} setting. The bias from poor frequency separation is not specific to MUSIC~\cite{RifeBoorstyn1976, ABEYSEKERA20082302}. We did not rule out a contribution to the bias from model order mismatch due to underestimating the signal subspace.

We identify the following opportunities to extend the work herein presented. First, the time series studied in this work employed a sampling scheme which used equidistant time points $t_n = n\Delta t$ and a uniform sampling rate. There are more general schemes for distributing time points, such as exponentially spaced time-points \cite{Kitaev2002ClassicalAQ, Kimmel_et_al_2015} $t_n = 2^n \Delta t$ or non-uniform sampling rates \cite{LinTong2022}. A study of the potential advantage attained by \ac{DE} is still lacking in these setups. Second, we have studied only one such circuit and post-processing procedure for \ac{DE} vs \ac{IE}. There may be alternative circuits and post-processing procedures for estimating $E_0-F_0$. Third, our study in the \ac{DE} setting employed only a single main-register observable $O=I$ to connect $\ket{E_0}$ and $\ket{F_0}$. Thus no measurements were performed on the main register. When $\braket{E_0}{F_0}$ is weak (e.g. for distant molecular geometries), measurements on the main register could be used to include observables which increase $\sandwich{E_0}{O}{F_0}$. Fourth, since our focus is the comparison of direct and independent estimation, we used a Gaussian white-noise model for simplicity; the actual shot-noise variances depend on both time and the observable and change the prefactors, but not the scaling, of our error laws. A natural next step is maximum-likelihood estimation with the exact shot-noise model, which is asymptotically Gaussian and attains the corresponding Cram\'{e}r--Rao bound~\cite{lehmann1998theory,vandervaart1998asymptotic}.\\ 

\section*{Note}
Near the completion of this manuscript, the authors became aware of Ref.~\cite{matsumoto2026quantumalgorithmdirectestimation}, which also extends the work of \citet{Sugisaki2022gradient} by attempting to compute energy differences between closely separated Hamiltonians $H(\lambda)$ and $K(\lambda + \delta\lambda)$ --- but with a classical post-processing approach inspired by Ref.~\cite{LinTong2022}. The authors of Ref.~\cite{matsumoto2026quantumalgorithmdirectestimation} similarly compare the resource advantage of direct vs.\ indirect estimation when the initial state has its dominant overlap with the ground states of $H$ and $K$. For direct estimation, the primary advantage comes from a reduced sampling complexity: by exploiting the smaller scale of the target energy difference, they allow for a larger $\Delta t$ while keeping $T$ fixed. This is in contrast to this work, which attempts an analysis of circuit depth reduction for direct estimation. Furthermore, we consider points separated further along the potential energy surface and try to quantify advantage in terms of $\left|\braket{E_0}{F_0}\right|$.

\section*{AI disclosure}
During the preparation of this work, the authors used Claude (Anthropic) and ChatGPT (OpenAI) models to assist with literature searches, programming tasks, technical discussions, derivation and verification of mathematical expressions, manuscript review for errors and inconsistencies, and refinement of wording and mathematical typesetting.
All AI-assisted contributions were reviewed and independently verified by the authors, who take full responsibility for the content of the manuscript.

\section*{Acknowledgments}
This work has been funded by the German Federal Ministry of Research, Technology and Space (BMFTR) within the research program ``Quantum Systems'' via the joint project NOGS (grant numbers 01N124234B and 01N124234A) as well as by the Fujitsu Germany GmbH as part of the endowed professorship ``Quantum Inspired and Quantum Optimization.''

\begin{acronym}[POVM]
\acro{ACES}{averaged circuit eigenvalue sampling}
\acro{AGF}{average gate fidelity}
\acro{AP}{Arbeitspaket}
\acro{ASpec}{algorithmic shadow spectroscopy}

\acro{BK}{Bravyi-Kitaev}
\acro{BOG}{binned outcome generation}

\acro{CFG}{context-free grammar}
\acro{CFL}{context-free language}
\acro{CNF}{conjunctive normal form}
\acro{CP}{completely positive}
\acro{CPT}{completely positive and trace preserving}
\acro{cs}{computer science}
\acro{CS}{compressed sensing} 
\acro{ctrl-VQE}{ctrl-VQE}

\acro{DAQC}{digital-analog quantum computing}
\acro{DD}{dynamical decoupling}
\acro{DFA}{deterministic finite automaton}
\acrodefplural{DFA}{deterministic finite automata}
\acro{DFE}{direct fidelity estimation} 
\acro{DFT}{discrete Fourier transform}
\acro{DL}{deep learning}
\acro{DM}{dark matter}
\acro{DOA}{direction of arrival}
\acro{DE}{direct estimation}
\acro{IE}{independent estimation}

\acro{FFT}{fast Fourier transform}

\acro{GS}{ground-state}
\acro{GST}{gate set tomography}
\acro{GTM}{gate-independent, time-stationary, Markovian}
\acro{GUE}{Gaussian unitary ensemble}

\acro{HOG}{heavy outcome generation}

\acro{irrep}{irreducible representation}
\acro{IE}{independent estimation}

\acro{LBA}{linear bounded automaton}
\acrodefplural{LBA}{linear bounded automata}
\acro{LDPC}{low density partity check}
\acro{LP}{linear program}

\acro{MAGIC}{magnetic gradient induced coupling}
\acro{MAX-SAT}{maximum satisfiability}
\acro{MBL}{many-body localization}
\acro{MIP}{mixed integer program}
\acro{ML}{machine learning}
\acro{MLE}{maximum likelihood estimation}
\acro{MMP}{matrix mortality problem}
\acro{MPO}{matrix product operator}
\acro{MPS}{matrix product state}
\acro{MS}{M{\o}lmer-S{\o}rensen}
\acro{MSE}{mean squared error}
\acro{MTM}{Multi-tape Turing machine}
\acro{MUBs}{mutually unbiased bases} 
\acro{mw}{micro wave}

\acro{NFA}{non-deterministic finite automaton}
\acrodefplural{NFA}{non-deterministic finite automata}
\acro{NISQ}{noisy and intermediate scale quantum}
\acro{NTM}{non-deterministic Turing machine}
\acro{PTM}{probabilistic Turing machine}

\acro{ONB}{orthonormal basis}
\acroplural{ONB}[ONBs]{orthonormal bases}

\acro{PCP}{Post correspondence problem}
\acro{PDA}{pushdown automaton}
\acro{POVM}{positive operator valued measure}
\acro{PQC}{parametrized quantum circuit}
\acro{PSD}{positive-semidefinite}
\acro{PSR}{parameter shift rule}
\acro{PVM}{projector-valued measure}

\acro{QAOA}{quantum approximate optimization algorithm}
\acro{QBF}{quantified Boolean formula}
\acro{QC}{quantum computation}
\acro{QEC}{quantum error correction}
\acro{QEM}{quantum error mitigation}
\acro{QFT}{quantum Fourier transform}
\acro{QM}{quantum mechanics}
\acro{QML}{quantum machine learning}
\acro{QMT}{measurement tomography}
\acro{QPE}{quantum phase estimation}
\acro{QPT}{quantum process tomography}
\acro{QPU}{quantum processing unit}
\acro{QUBO}{quadratic binary optimization}
\acro{QWC}{qubit-wise commutativity}

\acro{RB}{randomized benchmarking}
\acro{RBM}{restricted Boltzmann machine}
\acro{RDM}{reduced density matrix}
\acro{rf}{radio frequency}
\acro{RIC}{restricted isometry constant}
\acro{RIP}{restricted isometry property}
\acro{RMSE}{root mean squared error}
\acro{ROBP}{read once branching program}

\acro{SDP}{semidefinite program}
\acro{SFE}{shadow fidelity estimation}
\acro{SIC}{symmetric, informationally complete}
\acro{SNR}{signal to noise ratio}
\acro{SPAM}{state preparation and measurement}
\acro{SPSA}{simultaneous perturbation stochastic approximation}
\acro{SA}{Spectrum Amplification}

\acro{TT}{tensor train}
\acro{TM}{Turing machine}
\acro{TV}{total variation}

\acro{VC}{vertex cover problem}
\acro{VQA}{variational quantum algorithm}
\acro{VQE}{variational quantum eigensolver}

\acro{XEB}{cross-entropy benchmarking}

\end{acronym}

\bibliography{references}

\clearpage

\appendix
\pdfbookmark[0]{Appendix}{sec:appendices}
\crefalias{section}{appendix}
\crefalias{subsection}{appendix}

\section{Super-resolution algorithms}
\label{appendix:signal_processing}
This appendix collects the signal-processing background for the methods used in the main text.
We first derive classical-MUSIC in the noiseless and then in the noisy setting, and then introduce root-MUSIC and ESPRIT as variants that avoid a grid search. 
We next describe temporal smoothing, which restores the rank of the autocorrelation matrix, and close with the modifications needed when only a single time series is available. 
The computational complexity of each algorithm is stated alongside it.

\subsection{Classical-MUSIC}
MUSIC splits the eigenvectors of the autocorrelation matrix into a signal subspace, spanned by the Vandermonde vectors of the frequencies present in the data, and an orthogonal noise subspace. 
The frequencies are then recovered as the points at which a steering vector becomes orthogonal to the noise subspace. 
We first set up this construction for noiseless data, where the two subspaces separate exactly, and then describe what changes once the time series carry shot noise. 

\subsubsection{Noiseless case}
The MUSIC algorithm  (Multiple Signal Classification) was first introduced by Schmidt in 1986 \cite{originalMUSIC} to estimate the direction of arrival of sources impinging on a sensor. The algorithm has since been repurposed for frequency estimation, either with a single signal (``single-snapshot'' MUSIC~\cite{singlesnapshotmusic}) or for many signals (``multi-snapshot'' MUSIC~\cite{Li_2022}). We review the basic theory of the algorithm here.
Assume that an arbitrary signal vector can be written as
\begin{align}
f_{m}[n]=&\sum_{k=0}^{s-1}A_{mk}\e^{\i\,\omega_k\,n\,\Delta t} \label{eq:f_equals}\\
            =&\sum_{k=0}^{s-1}A_{mk}\Phi_{kn},
\end{align}
where $A\in\CC^{N_{o}\times s}$ is the amplitude matrix and
$\Phi_{kn}=\e^{\i\,\omega_{k}\,n\,\Delta t}$ is the Fourier/Vandermonde
matrix. Note that we are not assuming real time series; therefore, there are $s$ frequencies rather than $2s$. Furthermore, assume that the frequencies satisfy the Shannon-Nyquist sampling rate, i.e.\ $\Delta t$ is chosen such that all frequencies are distinct modulo $2\pi/\Delta t$.

If we define the signal matrix $D\in\CC^{N_{o}\times N_{T}}$
as
\[
D_{mn}=f_{m}[n],
\]
then it can be expressed as
\[
D=A\Phi.
\]
Therefore, the covariance matrix $C$ can be expressed as
\begin{align}\label{eq:autocorrelation_noisless}
 C & =\frac{1}{N_{o}}\,D^{\dagger}\,D\\
 & =\frac{1}{N_{o}}\,\Phi^{\dagger}\left(A^{\dagger}\,A\right)\,\Phi.
\end{align}
It holds that $\text{rank}(\Phi)=s$ for distinct frequencies and $N_T\geq s$. If $\text{rank}(A)=s$ for $N_o\geq s$, then $C$ has rank $s$ and so $C$ has eigenspectrum
\[
    \text{spec}(C) = \{\lambda_1, \lambda_2, \dots, \lambda_s, 0, \dots, 0 \},
\]
with associated eigenvectors
\[
    \text{eigenvectors}(C) = \{v_1, \dots , v_s, v_{s+1} \dots v_{N_T}\}.
\]

Because $C$ has a non-zero eigenvalue for each frequency contained in the signal matrix $D$, the space spanned by the eigenvectors $\{v_1, \dots , v_s\}$ is appropriately referred to as the signal subspace, whereas the space spanned by remaining eigenvectors $\{v_{s+1}, \dots , v_{N_T}\}$ is referred to as the noise subspace.

Because the matrix $C$ is positive semi-definite, its range (the space spanned by its non-zero eigenvalued eigenvectors) is the same as the range of $D^\dagger$ (the space spanned by D's rows). This means any eigenvector $\{v_1, \dots, v_s \}$ can be expressed as $\sum_m b_m f^\star_m$, with $b_m \in \CC$, and $f_m$ defined as in \eqref{eq:f_equals} and viewed as a sum of complex exponentials over the negation of the frequencies of $\eqref{eq:f_equals}$.

Therefore, we have that an arbitrary signal vector
\begin{equation}\label{eq:steering_vector_classical_MUSIC}
\phi (\omega)=\frac{1}{\sqrt{N_{T}}}\left[1, \ \e^{-\i\,\omega\,\Delta t}, \ \dots, \ \e^{-\i\,\omega (N_T-1)\Delta t}\right]^{\top},
\end{equation}
 will lie in the signal subspace when $\omega \in \{\omega_k\}$, where $\{\omega_k\}$ are the frequencies of \eqref{eq:f_equals}.

Using the signal subspace projector $P_{s} = \sum_{k=1}^{s}v_k v^\dagger_k$, we can construct the MUSIC function
\begin{equation}\label{eq:MUSIC_function_noiseless}
q(\omega)\coloneqq \left\Vert (\1-P_{s})\phi(\omega)\right\Vert _{2}^{2},
\end{equation}
provided that $N_T\geq s +1$.
If $\omega \in \{\omega_k\}$, then $\phi(\omega)$ will live entirely in the signal subspace and therefore $q(\omega)=0$.

The original formulation of the MUSIC algorithm plots the reciprocal of the MUSIC function $J(\omega)=1/q(\omega)$, $\omega \in \left[-\pi/\Delta t, \pi/\Delta t\right)$, and identifies the frequencies $\{\omega_k \}$ as the $s$ largest peaks of $J(\omega)$.
In the noiseless case, the MUSIC algorithm can guarantee an exact recovery of the frequencies $\{\omega_k\}$ \cite{FannjiangLiLiaoGradientMUSIC}.

\subsubsection{Noisy case}
When signals are modified to include additive noise, the signals $\eqref{eq:f_equals}$ are then modified with a noise term such that the noisy signal $\tilde{f}_m[n]$ can be written as
\begin{equation}
\tilde{f}_m[n] = f_m[n] + \eta_m[n].
\end{equation}

The noisy autocorrelation matrix is then constructed as
\begin{align}
\tilde{C} &= \frac{1}{N_o}\,\tilde{D}^\dagger\,\tilde{D} \\
    &= \frac{1}{N_o}\,(D^\dagger + \eta^\dagger)\,(D + \eta) \\
    &= \frac{1}{N_o}\,\left( D^\dagger\,D + D^\dagger\,\eta + \eta^\dagger\,D + \eta^\dagger\,\eta \right).
\end{align}

If the noise is uncorrelated with the signals, we expect $\EE[D^\dagger \eta] = \EE[\eta^\dagger D]=0$.
For uncorrelated zero-mean noise with a constant variance $\sigma^2$, we expect the noise autocorrelation matrix to have expectation $\EE\left[\eta^\dagger\,\eta/N_o \right] = \diag(\sigma^2, \dots, \sigma^2) = \sigma^2 \1$. Thus, under the previous assumptions, the noisy autocorrelation matrix has expectation
\begin{equation}
    \EE[ \tilde{C} ] = \frac{1}{N_o}\,D^\dagger\,D + \sigma^2 \1.
\end{equation}
Therefore in this noisy setting, the eigenspectrum of $\tilde{C}$ looks like
\begin{equation}
    \spec(\EE [\tilde{C} ]) = \{\lambda_1 + \sigma^2, \lambda_2 +  \sigma^2, \dots, \lambda_s +  \sigma^2,  \sigma^2, \dots,  \sigma^2 \}.
\end{equation}
Thus the noise subspace eigenvalues are now proportional to the noise variance $\sigma^2$. In reality, one has access to $\tilde{C}$, rather than $\EE[\tilde{C}]$, and the noise subspace eigenvalues spread around $\sigma^2$, rather than lying at $\sigma^2 $ exactly.

In the practical noisy setting, one typically identifies the signal subspace by inspecting $\spec(\tilde{C})$ and identifying a discontinuity in the eigenspectrum, signifying the jump from $\sigma^2$ to $\lambda_s + \sigma^2$ in the spectrum. The remainder of the algorithm proceeds the same as in the noiseless case. Once the signal subspace has been identified, the noisy signal subspace projector $\tilde{P}_{s} = \sum_{k=1}^{s} \tilde{v}_k \tilde{v}_k^\dagger$ is used to construct the corresponding noisy MUSIC function $\tilde{q}(\omega)$. The frequencies $\{\omega_k \}$ are then identified from the peaks of the reciprocal noisy MUSIC function $1/\tilde{q}(\omega)$, analogously to the noiseless case.

\subsubsection{Computational complexity}
Forming the autocorrelation matrix $C$ has complexity $\mathcal{O}(N_o N_T^2)$. Diagonalizing $C$ then requires $\mathcal{O}(N_T^3)$ operations. Forming the noise-subspace projector $\1-P_s$ requires at worst $\mathcal{O}(s N_T^2)$ operations. Computing $q(\omega)$ for a single value of $\omega$ requires a worst-case scaling of $\mathcal{O}(N_T^2)$. Thus plotting $q(\omega)$ over a discrete grid of $n_g$ values has worst-case complexity $\mathcal{O}(n_gN_T^2)$.

\subsection{Root-MUSIC}
Root-MUSIC keeps the subspace split of classical-MUSIC but replaces the grid scan of the imaging function by a polynomial root-finding problem, so that the attainable accuracy no longer depends on the grid spacing. 
As before, we begin with the noiseless case and then describe how the roots behave once noise perturbs the signal subspace.

\subsubsection{Noiseless case}
Classical MUSIC requires a grid scan of the reciprocal MUSIC function \eqref{eq:MUSIC_function_noiseless} in order to extract $s$ peaks corresponding to the target frequencies. A modification of MUSIC which avoids this grid search is referred to as root-MUSIC \cite{rootmusic}. It formulates the frequency extraction as a root-finding problem rather than a grid search.

In root-MUSIC, one finds the eigenspectrum of $C$ and constructs the signal-subspace projector $P_s$, exactly as in classical-MUSIC\@. One then defines the generic steering vector as
\begin{equation}\label{eq:steering_vector_root_MUSIC}
\phi (z)=\frac{1}{\sqrt{N_{T}}}\left[1, \ z, \ \dots, \ z^{N_T-1}\right]^{\top}.
\end{equation}

Note that \eqref{eq:steering_vector_root_MUSIC} is equivalent to \eqref{eq:steering_vector_classical_MUSIC} for $z=\e^{-\i\,\omega\,\Delta t}$.

Using \eqref{eq:steering_vector_root_MUSIC}, one then constructs the root-MUSIC function
\begin{equation}\label{eq:root_MUSIC_function}
Q(z) \coloneqq   \phi(1/\bar{z})^\dagger(\1-P_{s})\phi(z),
\end{equation}
where $\bar{z}$ denotes the complex conjugate of $z$. Note that the root-MUSIC function \eqref{eq:root_MUSIC_function} reduces to the MUSIC function \eqref{eq:MUSIC_function_noiseless} for $z=\e^{-\i\,\omega\,\Delta t}$.

The root-MUSIC function \eqref{eq:root_MUSIC_function} can be written as a polynomial
\begin{equation}\label{eq:root_MUSIC_function_expansion}
Q(z) = \frac{1}{N_T}\sum_{j=-N_T+1}^{N_T-1} q_j z^j,
\end{equation}
where the coefficients $q_j$ can be extracted from $I - P_s$ as
\begin{equation}
q_{j}= \sum_{k=0}^{N_{T}-1-j}(\1-P_s)_{k,k+j},\quad j\geq0,
\end{equation}
and $q_j=q^\star_{|j|}$ for $j<0$.

The function $z^{N_T-1}Q(z)$ is a polynomial with $2N_T - 2$ roots. Due to the conjugate symmetry of the coefficients $q_j$, these roots come in pairs as $(z, 1/\bar{z})$. One can extract the roots of $z^{N_T-1}Q(z)$ by first computing the coefficients $q_j$, and then computing the eigenvalues of the associated companion matrix.

In the noiseless setting, the polynomial $z^{N_T-1}Q(z)$ will have $s$ double-roots which lie on the unit circle - one pair for each target frequency $\{ \omega_k\}$ \cite{HuberLi2026rootMUSIC}. Parameterizing these roots as $z_k = \e^{-\i \omega_k \Delta t}$, the target frequencies can then be computed as
\begin{equation}
\omega_k = -\frac{\arg(z_k)}{\Delta t}.
\end{equation}

\subsubsection{Noisy setting}
In the noisy setting, the signal subspace is perturbed, and the frequency roots of $z^{N_T-1}Q(z)$ will be pushed off the unit circle. In this setting, the convention for root-MUSIC is to search for the $s$ frequencies closest to the unit circle. Due to the $(z, 1/\bar{z})$ symmetry pairing of the roots, we can avoid extracting the same frequency twice by only taking the $s$ roots which lie closest to the unit circle from the \textit{inside}.

\subsubsection{Computational complexity}
Root-MUSIC follows the same complexity as classical-MUSIC until forming the noise-subspace projector $\1-P_s$. Computing all coefficients $q_j$ of the root-MUSIC polynomial $Q(z)$ requires $\mathcal{O}(N_T^2)$ operations and extracting the roots of the polynomial e.g.\ via a companion matrix requires $\mathcal{O}(N_T^3)$ operations.

\subsection{ESPRIT}
ESPRIT is another so-called super-resolution frequency estimation algorithm. Like MUSIC, it constructs the autocorrelation matrix \eqref{eq:autocorrelation_noisless} and subsequently extracts the signal subspace $\{v_1, \dots , v_s\}$. It then constructs the signal subspace matrix $U_s$, whose columns are the signal subspace eigenvectors $\{v_1, \dots , v_s\}$. Let $U_0$, $U_1 \in \CC^{(N_T-1)\times s}$ be two submatrices of $U_s$ with the last and first row of $U$ removed respectively. ESPRIT constructs the matrix
\begin{equation}
    \Xi = U_0^+ U_1,
\end{equation}
where $(\cdot)^{+}$ denotes the pseudoinverse.
The eigenvalues of $\Xi$ are then of the form $\xi_k=\e^{-\i\,\omega_k\Delta t}$, from which the frequency estimates $\{\omega_k\}$ are extracted as $\{\omega_k\} = -\arg{\{\xi_k\}}/\Delta t$.
Similar to MUSIC, the ESPRIT algorithm can also guarantee exact recovery of the frequencies $\{\omega_k\}$ in the noiseless limit.

\subsubsection{Computational complexity}
Similarly to MUSIC, ESPRIT requires $\mathcal{O}(N_o N_T^2)$ operations to construct the autocorrelation matrix $C$ and another $\mathcal{O}(N_T^3)$ for diagonalization. The complexity for constructing $\Xi$ is then dominated by computing $U_0^+$ and $U_0^+U_1$, which both require $\mathcal{O}(s^2N_T)$ operations. Lastly extracting $\{\xi_k\}$ requires $\mathcal{O}(s^3)$ operations.

\subsection{Temporal smoothing}\label{sec:temporal_smoothing}
If the autocorrelation matrix $C$ is rank deficient, this can reduce the sharpness of frequency estimates from MUSIC and ESPRIT\@. Possible reasons for this deficiency can be due to a single time series being employed, meaning $D$ is rank-$1$ and therefore $C$ is rank-$1$, or due to correlated amplitudes in the signals, leading to a deficiency in the rank of $A$. The technique of temporal\footnote{In the context of \ac{DOA} estimation, the windowing process is typically referred to as \textit{spatial} smoothing. In the context of frequency estimation, the horizontal axis of $D$ represents time rather than space and therefore we use the phrase \textit{temporal} smoothing in this work.}  smoothing \cite{ShanWaxKailath1985} is often employed to handle this rank deficiency. Temporal smoothing works by breaking the signal matrix $D$ into several overlapping time windows. An autocorrelation matrix is computed from $D$ over each of these windows. These autocorrelation matrices are then averaged to obtain a temporally smoothed autocorrelation matrix with restored rank $s$ in the noiseless limit.

More specifically, an integer $M$ is chosen, which defines the length of the temporal window in the smoothing process. For this work, we always choose $M$ to be the closest integer to $N_T/2$~\cite{Hua1990MatrixPM}.

We then break $D$ up into $L=N_T -M +1$ different submatrices $D_l \in \CC^{N_o \times M}$, for $1\leq l \leq L$. An autocorrelation matrix $C_l = D_l^\dagger\,D_l/N_o$ is then constructed for each windowed signal matrix. Finally, the temporally smoothed autocorrelation matrix $C_\text{sm}$ is computed as the average over these windowed autocorrelation matrices
\begin{equation}
\tilde{C} = \frac{1}{L}\,\sum_l C_l.
\end{equation}

One should note that in performing the smoothing process, the dimensions of the autocorrelation matrix reduce from $N_T$ to $M=\round(N_T/2)$.
Furthermore, in order to ensure that $C_\text{sm}$ has rank $s$ in the noiseless limit, we must ensure that $L \geq s$ and $M\geq s+1$.

The reduced dimensions of the autocorrelation matrix effectively cut the number of time points in half and therefore reduce the resolution of the algorithm. However, the gain from restoring the rank of the autocorrelation matrix often offsets the loss from the reduced number of effective time points. 

\subsubsection{Computational complexity}
Taking $M$, $L\approx N_T/2$ such that $M$, $L\sim O(N_T)$, forming the $L$ submatrices $D_l$ has complexity $\mathcal{O}(N_oN_T^2)$. Forming each $C_l$ matrix and averaging over them has worst-case complexity $\mathcal{O}(N_oN_T^3)$. Thus the overall worst-case complexity of forming $C_\text{sm}$ is $\mathcal{O}(N_oN_T^3)$.

\subsection{MUSIC and ESPRIT for a single time-series}
Oftentimes, it may happen that one only has access to a single time series containing the relevant frequency content. In this setting, the autocorrelation matrix will only be at most rank-$1$. In the standard literature \cite{singlesnapshotmusic}, MUSIC and ESPRIT for frequency estimation for a single time series often start by first constructing a Hankel matrix. In this single time-series setting, the temporal smoothing approach reduces to the Hankel matrix approach commonly presented in most formulations of single time-series MUSIC and ESPRIT.

Furthermore, in the single time-series approach, MUSIC and ESPRIT often continue by constructing the signal subspace from the right singular vectors of the Hankel matrix $H$, i.e.\ the eigenvectors of $H^\dagger H$.
These singular vectors are formally equivalent to the eigenvectors of the autocorrelation matrix $H^\dagger H$, and both approaches lead to the same signal subspace. For the purposes of this paper, we take the latter approach.

\section{Derivation of \cref{eq:music_guarantee}}
\label{appendix:scaling_derivation}
We begin by taking Eq.~(32b) from \cite{RaoHari1989rootMUSIC}, which is an expression for the mean-square error in the estimation of the arrival angle $\theta_i$ for the case of two uncorrelated sources with equal power $P$:
\begin{align}\label{eq:MUSIC_DOA_guarantee}
\EE\left[|\Delta \theta_i|^2\right] &= \left(\frac{\lambda}{2\pi d \cos \theta_i}\right)^2 \frac{S_{MU,i}^{(2)}}{2L}\frac{1}{N} \notag \\
&\times \left(\frac{\sigma^2}{LP} + \left( \frac{\sigma^2}{LP} \right)^2 \left( \frac{2\sqrt{3}}{L (\omega_1-\omega_2)\Delta t} \right)^2 \right).
\end{align}

Here the quantities $L$ and $N$ represent the number of sensors in the antenna array and the number of snapshots taken at each individual sensor, respectively. The quantities $d$ and $\lambda$ represent the separation between sensors and the wavelength of the incident signals on them. Lastly, $\Delta t$ is the same time-spacing as defined in our main text. To translate \eqref{eq:MUSIC_DOA_guarantee} into the language of frequency estimation, we make the replacements
\begin{align}
L &\to N_T, \\
N &\to N_o, \\
P &\to |I|^2.
\end{align}

Furthermore, the error $\Delta \theta_i$ in the estimation of $\theta_i$ can be expressed in terms of the error of the frequency estimate $\omega_i$ as
\begin{equation}
\Delta\theta_i \to \left(\frac{\lambda}{2\pi d \cos \theta_i}\right)\Delta\omega_i \Delta t.
\end{equation}

The parameter sensitivity  $S_{MU}$ of root-MUSIC in the single-source setting is given by
\begin{equation}
S_{MU}^{(1)} = \frac{12 L}{(L-1)(L+1)}.
\end{equation}

Putting all of the above replacements into \cref{eq:MUSIC_DOA_guarantee}, we have
\begin{align}
\EE\left[|\Delta \omega_i \Delta t |^2 \right] &= \frac{S_{MU,i}^{(2)}}{S_{MU}^{(1)}}\frac{6}{(N_T-1)(N_T+1)} \frac{1}{N_o} \notag \\
&\times \Biggl[ \frac{\sigma^2}{N_T |I|^2} \notag \\
&\qquad + \left(\frac{\sigma^2}{N_T |I|^2}\right)^2 \left( \frac{2\sqrt{3}}{N_T (\omega_1-\omega_2)\Delta t} \right)^2 \Biggr] \\
&\approx \frac{S_{MU,i}^{(2)}}{S_{MU}^{(1)}} \Biggl[ \frac{6}{N_o}\left( \frac{\sigma^2 }{N_T^3 |I|^2} \right) \notag \\
&\quad + \frac{72}{N_o |\omega_1 - \omega_2|^2 } \left(\frac{\sigma^2}{N_T^3 \Delta t |I|^2} \right)^2 \Biggr] ,
\label{eq:music_guarantee_derivation}
\end{align}
where in going to the final line we have taken $N_T$ to be sufficiently large such that $\left[ (N_T-1)(N_T+1) \right]^{-1} \approx N_T^{-2}$ and we have rescaled the two-source parameter sensitivity $S_{MU,i}^{(2)}$ in terms of $S_{MU}^{(1)}$. Because $\Delta t$ in \eqref{eq:music_guarantee_derivation} remains fixed with each estimate of $\omega_i$, it can be factored out from the left-hand-side. Then dividing both sides by $\Delta t$ and defining $T \coloneqq N_T \Delta t$ ultimately yields
\begin{align}
\EE\left[|\Delta \omega_i |^2 \right] &\approx \frac{S_{MU,i}^{(2)}}{S_{MU}^{(1)}} \Biggl[ \frac{6}{N_o}\left( \frac{\sigma^2 \Delta t }{T^3 |I|^2} \right) \notag \\
&\quad + \frac{72}{N_o |\omega_1 - \omega_2|^2} \left(\frac{\sigma^2 \Delta t}{T^3 |I|^2} \right)^2 \Biggr].
\end{align}

The MUSIC sensitivity parameter $S_{MU,i}^{(2)}$ can be computed using~Eq.~(21) of Ref.~\cite{RaoHari1989rootMUSIC} as
\begin{equation}
S_{MU,i}^{(2)} = \frac{N_T(\Delta t)^2}
{\left\|(\1-P_s)\partial_\omega\phi(\omega_i)\right\|_2^2},
\end{equation}
where the steering vector $\phi(\omega)$ and signal subspace projector $P_s$ are defined as in \cref{appendix:signal_processing}. For the main text we define
\begin{align}
\chi_i = \frac{S_{MU,i}^{(2)}}{S_{MU}^{(1)}} 
        = \frac{(N_T^2-1)(\Delta t)^2}
{12\left\|(\1-P_s)\partial_\omega\phi(\omega_i)\right\|_2^2}.
\end{align}

\section{Derivation of \cref{eq:RMSE_amplification_full}}
\label{appendix:RMSE_amplification_derivation}
\begin{figure}[t]
    \centering
    \includegraphics[width=\linewidth]{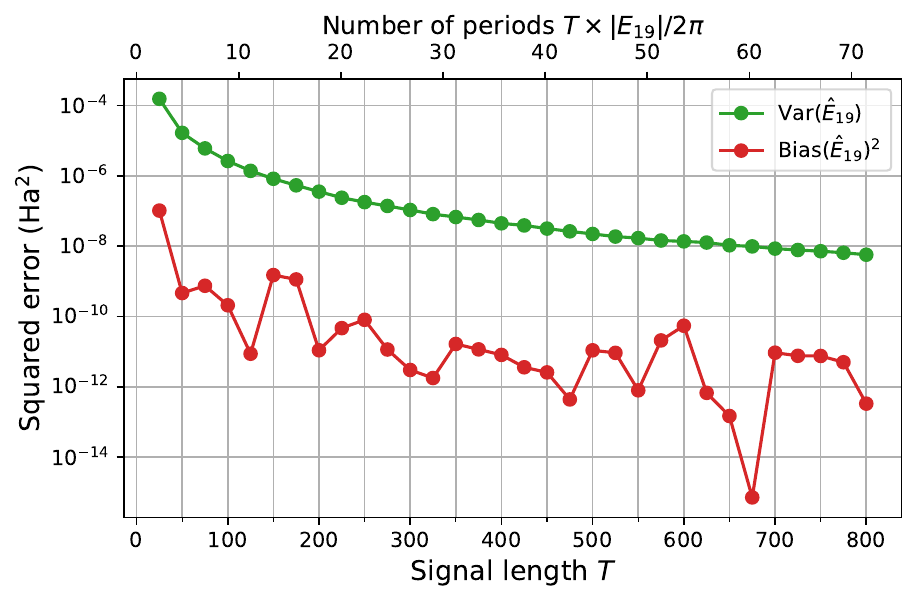}
    \caption{Variance and squared bias as a function of $T$ when applying root-MUSIC to the Loschmidt amplitude $\bra{\phi}e^{-iHt}\ket{\phi}$ with a single energy eigenstate $\ket{\phi}=\ket{E_{19}}$ of the spin-particle-number-symmetrized H-8 chain. This figure is used to support the assumption made in \Cref{eq:bias_assumption} -- that the bias contribution for single-frequency root-MUSIC is negligible relative to the variance. Parameters corresponding to the simulation: $\Delta t = 3.125$, $N_s = 15$, $N_e=2000$.}
    \label{fig:Bias_variance_vs_T_appendix}
\end{figure}

We consider a time-series of length $T$ with sufficiently separated frequencies ${\omega_j}$ such that the \ac{RMSE} of each frequency estimate $\hat{\omega}_j$ follows the root-MUSIC scaling \cite{RaoHari1989rootMUSIC,HuberLi2026rootMUSIC} as
\begin{equation}\label{eq:music_guarantee_appendix}
\RMSE(\hat{\omega}_j) \propto \frac{\sigma}{|I_j| T^{3/2}}.
\end{equation}
Here, $|I_j|$ is the amplitude at frequency $\omega_j$ and $\sigma^2$ is the noise variance of the time series, which is assumed to be Gaussian.

If we have a random variable $Z$ defined as the difference of the random variables $X$ and $Y$, i.e.\ $Z\coloneqq X-Y$, then its \acf{RMSE} $\RMSE(Z)=\sqrt{\EE[(Z-z)^2]}$, where $z$ is the true  value, can be written in terms of the \ac{RMSE} of $X$ and $Y$ as
\begin{equation}\label{eq:RMSE_dependence_bias}
\RMSE(Z)^2 = \RMSE(X)^2 + \RMSE(Y)^2 - 2 b_x b_y,
\end{equation}
where we have assumed that $X$ and $Y$ are independent such that $ \EE[(X-x)(Y-y)]=\EE[(X-x)]\EE[(Y-y)]$ and $b_x\coloneqq\EE[X-x]$, $b_y\coloneqq\EE[Y-y]$ are the biases in the estimates for $x$ and $y$ respectively.

The \ac{RMSE} of an estimator for $X$ or $Y$  can be decomposed into components corresponding to the variance and bias of the respective estimators
\begin{equation}\label{eq:RMSE_decomposition}
\begin{aligned}
\RMSE(X)^2 &= \Var(X) + b_x^2, \\
\RMSE(Y)^2 &= \Var(Y) + b_y^2,
\end{aligned}
\end{equation}
where $\Var(X)\coloneqq \EE[(X-\EE[X])^2]$. Rewriting \eqref{eq:RMSE_dependence_bias} in terms of \eqref{eq:RMSE_decomposition} leads to
\begin{equation}\label{eq:RMSE_dependence_bias_alt}
\RMSE(Z)^2 = \Var(X) + \Var(Y) + (b_x- b_y)^2.
\end{equation}

Under the assumption that the bias term in \eqref{eq:RMSE_dependence_bias_alt} is small relative to the variance terms, i.e.\ 
\begin{equation}\label{eq:bias_assumption}
b_x^2, \ b_y^2 \ll \Var(X), \Var(Y),
\end{equation}
we can neglect $b_x$, $b_y$ in \eqref{eq:RMSE_dependence_bias_alt} and therefore also in \eqref{eq:RMSE_dependence_bias}. We perform a numerical experiment in \cref{fig:Bias_variance_vs_T_appendix} to test this assumption. Taking the square root of both sides of \eqref{eq:RMSE_dependence_bias} then gives
\begin{equation}\label{eq:RMSE_decomposition_final}
\RMSE(Z) = \sqrt{\RMSE(X)^2 + \RMSE(Y)^2}.
\end{equation}

If we now let $X$ and $Y$ correspond to the estimates for ground-state energies $E_0$ and $F_0$ respectively, then using \eqref{eq:music_guarantee_appendix} and \eqref{eq:RMSE_decomposition_final}, the \ac{RMSE} of $\hat{E_0}-\hat{F_0}$ can be written as
\begin{align}\label{eq:estimator_decomposition}
\RMSE(\hat{E}_0 - \hat{F}_0) &= \sqrt{\RMSE(\hat{E}_0)^2 + \RMSE(\hat{F}_0)^2} \\
&\sim \sqrt{\frac{\sigma_H^2}{|I_{E_0}|^2T_I^{3}} + \frac{\sigma_K^2}{|I_{F_0}|^2T_I^{3}}} \\
&= \frac{1}{T_I^{3/2}}\sqrt{\frac{|I_{F_0}|^2\sigma^2_H + |I_{E_0}|^2\sigma^2_K}{|I_{E_0}|^2|I_{F_0}|^2}} \\ \label{eq:RMSE_individual_appendix}
&= \frac{1}{T_I^{3/2}}\sqrt{\frac{|d_0|^4\sigma^2_H + |c_0|^4\sigma^2_K}{|c_0|^4 |d_0|^4}},
\end{align}
where in going to the last line we have set $I_{E_0}=|c_0|^2$
and $|I_{F_0}|=|d_0|^2$, which correspond to the ground state fidelities of Hamiltonians $H$ and $K$ respectively. The cross-terms corresponding to the biases in the estimates for $E_0$ and $F_0$ have been neglected as discussed above.

Next we examine the estimate $E_0-F_0$ using \ac{DE} of the Hamiltonian gadget $\tilde{H}$ as presented in \cref{sec:Hamiltonian_gadget}. Using \eqref{eq:music_guarantee_appendix} we have that
\begin{align}
\RMSE(\widehat{E_0-F_0}) &\sim \frac{\sigma_{\tilde{H}}}{|I_{E_0-F_0}| T_D^{3/2}} \\ \label{eq:RMSE_gadget_appendix}
&= \frac{\sigma_{\tilde{H}}}{|c_0||d_0||\braket{E_0}{F_0}|T_D^{3/2}},
\end{align}
where in going to the second line we have set $|I_{E_0-F_0}|=|c_0||d_0||\braket{E_0}{F_0}|$ in accordance with Eq.~\eqref{eq:gadget_signal_final}. Next we take the ratio of \eqref{eq:RMSE_individual_appendix} to \eqref{eq:RMSE_gadget_appendix} in order to compare the amplification of the \ac{RMSE} when estimating $E_0-F_0$ using the Hamiltonian gadget, giving
\begin{align}\label{eq:RMSE_amplification_step_1}
\frac{\RMSE(\hat{E_0}-\hat{F_0})}{\RMSE(\widehat{E_0-F_0})} &\approx \frac{|\braket{E_0}{F_0}|}{|c_0| |d_0|} \\
&\quad \times\sqrt{\frac{{|d_0|^4\sigma^2_H+|c_0|^4 \sigma^2_K}}{\sigma^2_{\tilde{H}}}} \times \left(\frac{T_D}{T_I}\right)^{3/2}.
\end{align}

In the single-frequency setting, we have that $|c_0|=|d_0|=1$ and therefore \eqref{eq:RMSE_amplification_step_1} simplifies to
\begin{equation}\label{eq:RMSE_amplification_single_frequency_starting_point}
\frac{\RMSE(\hat{E_0}-\hat{F_0})}{\RMSE(\widehat{E_0-F_0})} \approx |\braket{E_0}{F_0}| \times \sqrt{\frac{{\sigma^2_H+ \sigma^2_K}}{\sigma^2_{\tilde{H}}}} \times \left(\frac{T_D}{T_I}\right)^{3/2}.
\end{equation}

Next we require expressions for $\sigma_{\tilde{H}}$, $\sigma_H$ and $\sigma_K$. The time series \eqref{eq:gadget_signal_final} obtained from a Hadamard test can be written as the expectation of the complex operator $\tilde{O} = (X + i Y)\otimes O$ with $O=\1$, as seen in \eqref{eq:gadget_expectation}. Thus the variance of the time-series \eqref{eq:gadget_signal_final} computed from the circuit in \Cref{fig:gadget_circuit} can be written as
\begin{align}
\text{Var}(\tilde{O}) &= \mean{\tilde{O}\tilde{O}^\dagger} - |\mean{\tilde{O}}|^2 \nonumber \\
                    &= 2 - |\sandwich{\Psi}{\e^{\i\,\tilde{H}\,t} \tilde{O} \e^{-\i\,\tilde{H}\,t}}{\Psi}|^2 \nonumber \\
                    &= 2 - |\sandwich{\phi}{\e^{\i\,H\,t}\e^{-\i\,K\,t}}{\psi}|^2 \nonumber \\
                    &= 2 - |\mean{E_0|F_0}|^2,
\end{align}
where, in going to the last line, we have assumed the single-frequency setting. In this setting we can thus obtain an exact expression for $\sigma^2_{\tilde{H}}$ as
\begin{equation}\label{eq:variance_direct_single_frequency}
\sigma_{\tilde{H}}^2 = \frac{2-|\mean{E_0|F_0}|^2}{N^D_s},
\end{equation}
where $N^D_s$ is the number of measurements per time point for each of the real and imaginary parts of the \ac{DE} time-series \eqref{eq:gadget_signal_final} (the total measurement count per time point is thus $2N^D_s$).

A similar analysis for $\sigma^2_H$ and $\sigma^2_K$ yields
\begin{align}\label{eq:variance_independent_single_frequency}
\sigma^2_H = \sigma^2_K &= \frac{2-1}{N^{I}_s} \nonumber \\
                        &= \frac{1}{N^{I}_s},
\end{align}
where we have used that $|\sandwich{\phi}{e^{-iHt}}{\phi}|^2=|\sandwich{\psi}{e^{-iKt}}{\psi}|^2=1$ in the single-frequency setting. Again, $N_s^{I}$ is the number of measurements per time point for each of the real and imaginary parts of the Loschmidt amplitudes $\sandwich{\phi}{e^{-iHt}}{\phi}$ and $\sandwich{\psi}{e^{-iKt}}{\psi}$ (the number of shots per time point per Loschmidt amplitude is thus $2N_s^I$).

We note that the noise variances \cref{eq:variance_direct_single_frequency} and \cref{eq:variance_independent_single_frequency} describe binomial noise according to the Hadamard test in \cref{fig:gadget_circuit}, whereas the \ac{RMSE} \cref{eq:music_guarantee_appendix} (derived from~\cite{RaoHari1989rootMUSIC}) assumes a Gaussian noise model. We assume that a sufficient number of shots are taken such that the binomial noise is approximately Gaussian according to the central limit theorem. Substituting \eqref{eq:variance_direct_single_frequency} and \eqref{eq:variance_independent_single_frequency} into \eqref{eq:RMSE_amplification_single_frequency_starting_point} finally yields
\begin{equation}\label{eq:RMSE_amplification_single_frequency_mid_point}
\frac{\RMSE(\hat{E_0}-\hat{F_0})}{\RMSE(\widehat{E_0-F_0})} \approx \frac{\sqrt{2} \ |\mean{E_0|F_0}|}{\sqrt{2-|\mean{E_0|F_0}|^2}} \times \sqrt{\frac{N_s^D}{N_s^I}} \times \left(\frac{T_D}{T_I}\right)^{3/2}.
\end{equation}

\section{Preservation of frequency differences under aliasing in the single-frequency setting}
\label{appendix:SN_single_frequency}
\begin{figure}[tb]
    \centering
    \includegraphics[width=\linewidth]{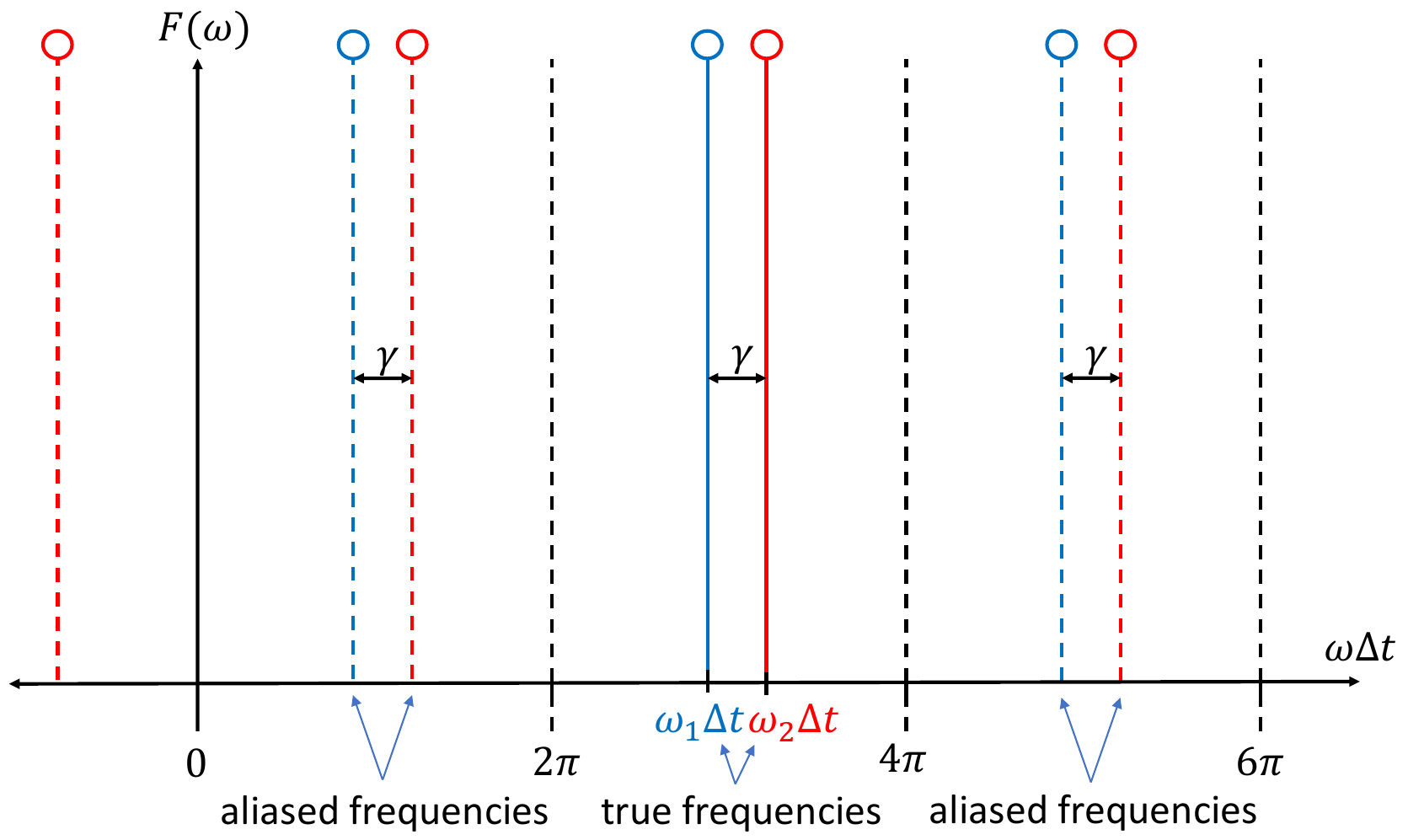}
    \caption{Aliasing intuition when estimating the difference of two frequencies from distinct time series. The $\omega \Delta t$ axis is shifted to the right by $\pi$ for illustrative purposes. The individual frequencies $\omega_1$, $\omega_2$ do not obey the Shannon-Nyquist condition \eqref{eq:SN_condition}. However, the periodic Fourier spectrum from each time series preserves the difference $\gamma \coloneqq (\omega_1-\omega_2)\Delta t$ after aliasing, provided that $\omega_1\Delta t$ and $\omega_2 \Delta t$ lie within the same $2 \pi$ interval. Thus the frequency difference $\omega_1 - \omega_2$ can still be estimated in the \ac{IE} setting despite $\omega_1 \Delta t$ and $\omega_2 \Delta t$ each individually violating the Shannon-Nyquist criterion.
    \label{fig:Aliasing_intuition}}
\end{figure}

When estimating a frequency $\omega_i$ from a time series consisting of complex exponentials $S(t_n)=\sum_j A_j e^{i\omega_j \Delta t n}$, $n\in\mathbb{N}_0$, the time step must be chosen to satisfy the Shannon-Nyquist sampling rate such that
\begin{equation}\label{eq:SN_condition}
\omega_i\Delta t \in [-\pi, \pi).
\end{equation}
This condition arises from the fact that the Fourier spectrum of $S(t)$ becomes periodic when a discrete time variable $t=t_n$ is introduced. To ensure that the target frequency $\omega_i$ lies within the first periodic interval of the Fourier spectrum, the condition \eqref{eq:SN_condition} must be obeyed\footnote{The interval in \eqref{eq:SN_condition} is sometimes also taken to be $[0, 2\pi)$, such as in \Cref{fig:Aliasing_intuition}.} -- otherwise the estimated $\hat{\omega}_i\Delta t$ will differ from the true $\omega_i \Delta t$ by an integer multiple of $2\pi$. In this case, $\hat{\omega}_i$ is said to be an \textit{alias} of $\omega_i$.

Consider now when one has two time series of a single frequency $S_1(t_n)=A_1 e^{i\omega_1 \Delta t n}$, $S_2(t_n)=A_2 e^{i\omega_2 \Delta t n}$. If $\omega_1$, $\omega_2$ do not satisfy the Shannon-Nyquist criteria \cref{eq:SN_condition} but $\omega_1\Delta t$, $\omega_2\Delta t$ still lie within the same $2\pi$ interval of the Fourier spectrum, the difference $\omega_1-\omega_2$ will still be preserved after estimating the aliased $\omega_1$ and $\omega_2$. A diagram representing this intuition is shown in \Cref{fig:Aliasing_intuition}. Thus one can conclude, that even if $\omega_1 \Delta t$ and $\omega_2 \Delta t$ each disobey \cref{eq:SN_condition} and are only correctly estimated up to aliasing, the aliasing effect will still preserve their difference provided that $(\omega_1 - \omega_2)\Delta t$ satisfies\footnote{There is the subtle case that $(\omega_1-\omega_2)\Delta t$ satisfies \cref{eq:SN_condition} but $\omega_1\Delta t$, $\omega_2 \Delta t$ do not lie within the same $2\pi$ interval of the Fourier spectrum. In this case, their difference can still be estimated from their aliases by joining the opposite ends of the first $2\pi$ interval and subtracting along this direction} \cref{eq:SN_condition}. This allows one to estimate $\omega_1 -\omega_2$ using the same $\Delta t$ for the \ac{DE} and \ac{IE} settings, despite the \ac{IE} setting being subject to aliasing on $\omega_1$ and $\omega_2$.

\begin{figure*}[!t]
    \centering
    \includegraphics[width=\linewidth]{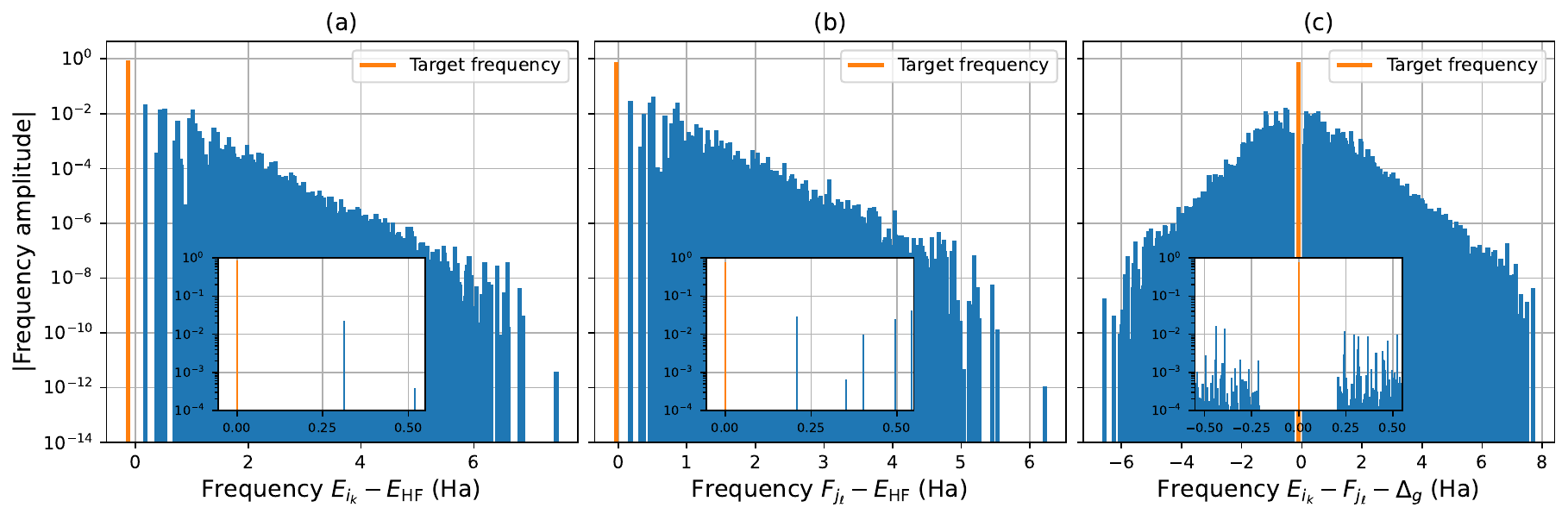}
    \caption{We reproduce \cref{fig:amplitudes_vs_frequencies} but this time the \ac{DE} frequencies in panel (c) have been shifted by $\Delta_g$ such that the minimum separation around $E_0-F_0$ matches the minimum separation of $F_0$ in panel (b).}
    \label{fig:amplitudes_vs_frequencies_shifted}

    \vspace{1em}

    \includegraphics[width=\dimexpr(\textwidth-\columnsep)/2\relax]{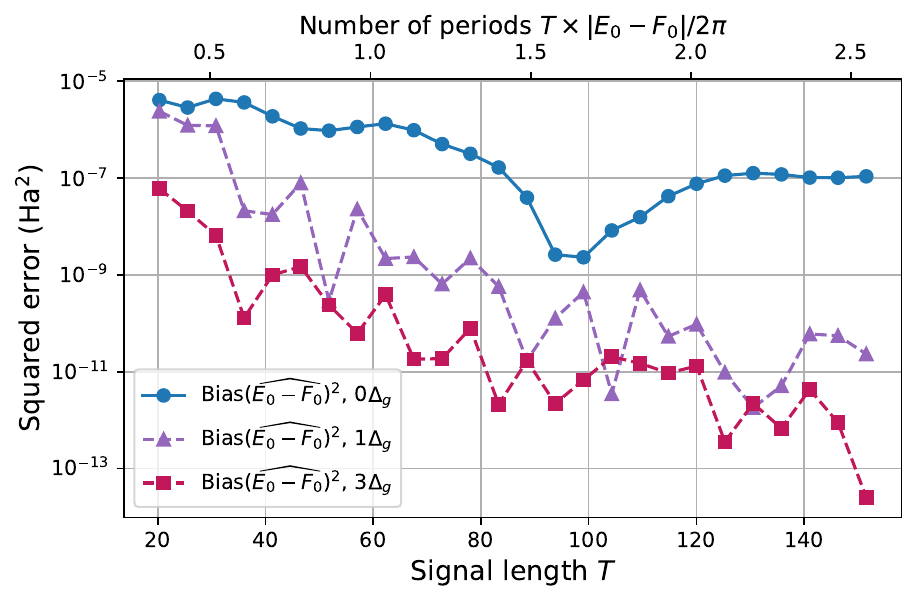}
    \caption{Biased squared as a function of $T$ for the same setup as \cref{fig:Variance_bias_RMSE_messy_initial_state} but in the noiseless ($N_s^D\to\infty$) \ac{DE} setting. As the separation around $E_0-F_0$ is increased, the contribution of the bias to the \ac{DE} root-MUSIC estimator becomes weaker. The bias is computed from a single estimate $N_e=1$. The profile of the bias for no frequency shifts is identical to the \ac{DE} bias profile of \cref{fig:Variance_bias_RMSE_messy_initial_state}. The time step $\Delta t=0.35$ is used for all experiments. No aliasing occurs as the gap is increased.}
    \label{fig:Bias_vs_T_shifted}
\end{figure*}

\section{Dependence of root-MUSIC bias on frequency separation}
\label{appendix:bias_dependence}
In this Appendix we repeat the numerical experiment of \Cref{fig:Variance_bias_RMSE_messy_initial_state} except that we now vary the minimum separation of the \ac{DE} target frequency and examine how the bias of the \ac{DE} estimator changes. We do this by shifting all frequencies of the \ac{DE} time series by the constant $\Delta_g$, so the minimum target separation now matches the minimum target separation of $F_0$ in the \ac{IE} setting. The \ac{IE} time-series and the \ac{DE} amplitudes remain unchanged. A plot of these shifted frequencies, similar to \cref{fig:amplitudes_vs_frequencies}, is shown in \cref{fig:amplitudes_vs_frequencies_shifted}.

The results of the repeated numerical experiment of \Cref{fig:Variance_bias_RMSE_messy_initial_state} are shown in \Cref{fig:Bias_vs_T_shifted}. Here we operate in the noiseless limit such that the bias can be computed from a single estimate $N_e=1$. One can see that as the separation of $E_0-F_0$ is increased, the root-MUSIC bias decays quicker.

\end{document}